\documentclass[xcolor=table, 12pt]{article}
\usepackage{amsmath, amsfonts, graphicx, graphics, bm, float, adjustbox, lscape, threeparttable, rotating, makecell, setspace, tabularx, multirow, booktabs, natbib, caption, subcaption, chngcntr}
\usepackage[table,xcdraw]{xcolor}
\usepackage{tikz}
\usetikzlibrary{arrows.meta}
\usepackage{amssymb}

\usepackage[utf8]{inputenc}
\usepackage[T1]{fontenc}
\usepackage[top=3cm,left=3cm,right=3cm,bottom=3cm]{geometry}
\usepackage[graphicx]{realboxes}
\usepackage [english]{babel}
\usepackage [autostyle, english = american]{csquotes}
\usepackage[all,cmtip]{xy} 
\MakeOuterQuote{"}
\usepackage[toc,page]{appendix}
\usepackage{hyperref}
\hypersetup{
	colorlinks=true,
	citecolor=blue,
	linkcolor=blue,
	filecolor=blue,      
	urlcolor=blue,
}

\usepackage{xcolor}
\definecolor{noteblue}{RGB}{0,80,160}

\newcommand{\fignote}[1]{\par\vspace{4pt}{\footnotesize\raggedright #1\par}}

\newcommand{\figbox}[2]{%
	\IfFileExists{#1}{\includegraphics[width=#2\textwidth]{#1}}%
	{\fbox{\parbox{#2\textwidth}{\centering\vspace{2cm}\texttt{\detokenize{#1}}\vspace{2cm}}}}}

\begin{document}

\title{Who Controls Global Production? Production and Ownership Networks in the Electronics Sector}

\author{Tommaso Ferraresi $^{\textrm{a}}$ \qquad
        Elisa Grugni $^{\textrm{b,c}}$ \qquad \\
        Filippo Gusella $^{\textrm{c,d}}$ \qquad
        Giorgio Ricchiuti $^{\textrm{c,d}}$}
\maketitle

\footnotesize{\begin{center}
  $^\textrm{a}$ \emph{Irpet, Istituto Regionale Programmazione economica Toscana};
  $^\textrm{b}$ \emph{Università degli Studi di Brescia};
  $^\textrm{c}$ \emph{Complexity Lab in Economics (CLE),
                       Università Cattolica del Sacro Cuore, Milano};
  $^\textrm{d}$ \emph{NetBheeLab, Università degli Studi di Firenze};
  \\[4pt]
\end{center}}

\date{}

\begin{abstract}
Recent geopolitical shocks have exposed the fragility of global production systems and a conceptual limitation in how economists represent them: input--output reconstructions of global value chains map where production takes place but do not reveal where control over production resides. We construct two country-level networks of production requirements activated by final demand for electronics, using the OECD Analytical AMNE database for 80 economies and a rest-of-the-world aggregate over 2000--2023. The networks cover all industries contributing directly or indirectly to this final demand, and their intermediate input flows are weighted by the value-added coefficient of the supplying node. The Production Network records intermediate input flows by country of production, while the Ownership Network reallocates the same flows to the country of the Global Ultimate Owner. The two networks share the same nodes and total weight, differing only in the assignment of economic flows. Using tools from network science, we show that the geography of control differs from that of production. Different economies emerge as key actors depending on the perspective adopted, and this divergence has become more pronounced among the most central countries over time. Centrality is more concentrated among the leading economies in the Ownership Network, although the gap between the two networks has narrowed. Our findings suggest that the geographical diversification of production does not necessarily translate into the diversification of ownership, highlighting the importance of accounting for both dimensions when assessing international economic dependencies. 
\end{abstract}

\bigskip

\bigskip
\section*{Acknowledgments}
Earlier versions of this paper were presented at the Conference of the Complex Systems Society (CSS, Siena, September 2025), WEHIA (Ancona, June 2026), CEF (Venice, Italy, July 2026), DCP26 (Pisa, July 2026), D-rEX (Florence, Italy, September 2026). The paper was also presented at the Department of Computer Science (UCL, London, November 2026) and at GREDEG, Université Côte Azur (Nice, France, December 2026). We thank the participants for their comments. Giorgio Ricchiuti gratefully acknowledges the Warburg Institute in London for providing a stimulating environment and generous hospitality.

\pagebreak

\section{Introduction}
\label{sec:intro}

Recent geopolitical tensions, technological restrictions and renewed industrial policies have brought the organisation of global production networks to the forefront of economic and policy debates. Input--output analysis and the literature on global value chains provide powerful tools for mapping production linkages, identifying interdependencies and assessing the geographical concentration of economic activities. However, the geography of production does not necessarily coincide with the geography of ownership. Firms operating in one country may ultimately be owned by entities located elsewhere, with potential
implications for strategic decisions, the jurisdictional reach of economic policies and the distribution of economic dependencies. Understanding global production therefore requires distinguishing where economic activities take place from where their ultimate owners are located.

This distinction also raises a broader methodological question. Economic networks are not uniquely defined objects: their topology depends on the economic relationships represented by their edges. Production and ownership networks capture different dimensions of the same economic system and may therefore generate different patterns of centrality, concentration and community structure. How sensitive, then, is the topology of an economic network to the definition of the underlying relationship?

Existing work largely looks at these two dimensions separately. Inter-country input--output (ICIO) tables, increasingly analysed as networks, describe global value chains by location of production
\citep{cerina2015world,amador2018whos,piccardi2024patterns}. Studies of corporate control map ownership ties, often running through chains of intermediate holdings \citep{vitali2011network,rungi2017global,mizuno2020power}. Yet a semiconductor fabricated in Taiwan may be controlled by a US firm, and an assembly plant in Vietnam may be owned through a Dutch holding company. To the best of our knowledge the closest contribution to ours is \citet{bontadini2026autonomy}, who study EU open strategic autonomy by combining ICIO-AMNE tables with bilateral output-by-owner information. They show that attributing production to the country of ultimate control can substantially alter the measured distribution of international sourcing and supplier positions.
Their focus, however, is on aggregate measures, leaving open whether this change in attribution also reshapes the \emph{network structure} of international production.

We address this question in the electronics sector (ISIC Rev.~4 C26), a research-intensive industry with long, multi-stage chains in which patents and technical standards make ownership particularly relevant. Using the OECD Analytical AMNE database for 2000--2023, we construct two country-level networks of the intermediate input flows, across all industries, activated by world final demand for electronics, with each flow weighted by the value-added coefficient of the supplying node. The \emph{Production Network} aggregates intermediate input flows by country of production. The \emph{Ownership Network} reallocates those same flows to the country of the Global Ultimate Owner (GUO, majority ownership $\geq 50\%$). By construction, the two networks represent the same economic flows from two different geographical perspectives: production and ultimate ownership. Network analysis allows us to quantify these differences, and a geopolitical perspective helps to interpret their potential relevance. Differences in topology do not, by themselves, establish differences in effective control or geopolitical vulnerability, but they can reveal ownership dependencies that a production-based representation leaves hidden. Assessing international economic dependencies requires looking beyond where production takes place and accounting for who ultimately owns it. This distinction is particularly relevant to the debate on strategic autonomy in times of geopolitical turmoil. Geographical diversification of production may reduce dependence on individual manufacturing locations without necessarily reducing dependence on a limited number of countries in which ultimate ownership is concentrated.

Our main findings are as follows. First, the two networks rank countries differently, and the difference is concentrated among the most central ones. Economies such as the United States, Japan and the Netherlands rank higher as owners than as producers, while Vietnam, Ireland and Hungary rank lower, and the correlation between the two rankings falls from 0.78 in 2000 to 0.63 in 2023 among the countries in the top 25 of at least one network, whereas over the full sample it stays between 0.94 and 0.98. Second, the ten most central countries hold a larger share of PageRank in the Ownership Network than in the Production Network in every year, although the gap narrows from 0.09 in 2000 to 0.05 in 2023, and the Herfindahl--Hirschman index points in the same direction until 2018. Third, intermediation is concentrated in few countries in both networks, with China replacing the United States as the main intermediary in production, and the community structure, which is weak in both networks, groups the United States with Canada and Mexico in production and with Europe in ownership. Two further results point in the same direction, although with less confidence: weighted distances are shorter in the Ownership Network in 22 of the 24 years, even if their ratio to the Production Network varies considerably over time, and the Ownership Network appears less hierarchical in terms of trophic incoherence. 

This paper contributes to the literature on global value chains by bringing corporate ownership into the analysis of production networks. While studies that attribute production to its ultimate owners have mainly focused on aggregate measures of international dependence, we investigate whether this attribution also reshapes the structure of economic interdependencies. By constructing two networks from the same underlying flows over 2000--2023, we assess how ownership changes countries' systemic relevance, the concentration of centrality and the community structure of international production. In doing so, we highlight a dimension of dependence that production-based representations may overlook, with implications for the assessment of strategic supply chains. 

The remainder of the paper is organized as follows. Section~\ref{sec:lit} reviews the related literature. Section~\ref{sec:data} describes the data and the construction of the two networks, and Section~\ref{sec:method} presents the methodology. Section~\ref{sec:res} reports the results: it compares the centrality and the concentration of the two networks, the divergence between their rankings, their intermediation and community structure, and finally the length of supply chains and the trophic levels of countries. Section~\ref{sec:concl} discusses the results and concludes. The Appendix describes the methodological details (Appendix~\ref{app:method}). 

\section{Related literature}
\label{sec:lit}

Inter-country input-output (ICIO) tables have become the standard tool to measure value added in Global Value Chains (GVC). They have been used to trace value added to the countries where it is ultimately absorbed \citep{johnson2012accounting}, to decompose gross exports \citep{hummels2001nature,koopman2014tracing,borin2023measuring}, and to attribute the value of a final good to all the countries and industries contributing to its production \citep{timmer2014slicing,los2015global}.

A more recent literature uses the same tables to study the \emph{structure} of production relationships as a network. \citet{cerina2015world} represent country-industries as nodes and intermediate sales between them as directed, weighted links, and use this network to identify direct trading partners and communities of closely connected industries. \citet{amador2017networks} instead link countries through the value added that one contributes to the other's exports and \citet{amador2018whos} use weighted network measures to distinguish the roles of the major economies within these linkages. \citet{piccardi2024patterns} move to the sectoral level and reconstruct the upstream network of individual target sectors. Their results show that two countries contributing similar amounts of value added to a chain may supply different industries, reach final producers through different intermediaries, or depend on different groups of partners, a heterogeneity that aggregate value-added would neglect. Related works on the geography of these linkages investigate their evolution through different stages of globalization: \citet{los2015global} document a rising share of value added originating outside the region of final production, while \citet{bontadini2025nearshoring} find that European chains have increased the share of foreign value added sourced within Europe.

Our analysis applies this approach to the production chain activated by final demand for a single industry, electronics, which is the archetypal case of fragmented and modular production \citep{sturgeon2002modular}. Closest to our work is \citet{cingolani2018international}, who use bilateral merchandise trade data to study production networks in electronics and in textiles and apparel. Their distinction between intermediate and final goods reveals how the geography of trade differs across production stages. Trade data, however, do not reveal the industry of use: a component shipped to a given destination may enter electronics assembly there or serve as an input into another industry, such as motor vehicles. Since the trading partners of an electronics producer depend on which downstream industries purchase its output, ICIO tables allow a sharper identification of the bilateral network.

Finally, electronics is also the sector in which the territorial attribution of production is most open to question. Assembly location and value capture often diverge \citep{dedrick2010profits}, and the proportionality assumption underlying ICIO tables is least credible where processing trade and intra-firm sourcing are pervasive \citep{koopman2014tracing}. This motivates moving toward the attribution of value added to the ultimate owner.

This step connects the paper to the literature on multinational enterprises and corporate control. Ownership and control are related but distinct concepts: equity stakes establish economic claims, whereas voting arrangements, pyramidal structures and indirect holdings can separate these claims from decision-making authority \citep{laporta1999corporate,aminadav2020corporate}. Within multinational groups, ownership boundaries shape productive relationships. \citet{alfaro2009intra} identify vertical relationships using subsidiary information and input-output tables, and \citet{alfaro2019internalizing} link integration decisions to firms' positions in global value chains and to contractual frictions. Technological relatedness and common ownership do not necessarily imply physical input flows between establishments \citep{atalay2014vertical}, although recent evidence documents a strong relationship between input-output linkages and intrafirm trade \citep{alfaro2025trade}.

Because control often runs through chains of intermediate holdings, immediate shareholdings give an incomplete picture of who ultimately decides. Network studies of ownership address this problem: \citet{vitali2011network} reconstruct the network of ownership ties among transnational corporations and show that a small, densely interconnected core, largely made up of financial institutions, holds a disproportionate share of the control over the economic value of the whole network; \citet{rungi2017global} investigate control within complex corporate hierarchies, and \citet{mizuno2020power} and \citet{mizuno2023flow} measure potential voting influence and the intermediate shareholders through which it is transmitted. The same logic has a geographical counterpart. Production sites, intermediate holding companies and ultimate owners may be located in different countries: \citet{fonseca2023globalization} document home bias in ultimate corporate control, and \citet{miricola2025ownership} show where intermediate affiliates sit within multinational ownership chains. Countries that host ownership intermediaries therefore need not retain their prominence once activity is attributed to ultimate owners.

Linking this literature to production accounts requires incorporating the ownership dimension into the ICIO framework. The OECD Analytical AMNE database provides such a link by distinguishing domestic- and foreign-owned activities and identifying the country of the ultimate controlling entity through bilateral output information \citep{cadestin2018multinational,oecd2026amne}. This distinction is particularly relevant in industries characterized by extensive multinational production and intangible assets, where the geographical location of production may differ substantially from the location of corporate control \citep{lipsey2010measuring}. However, the database remains an aggregate analytical framework and does not directly identify firm-level transactions or ownership relationships between individual suppliers and purchasers.

The closest contribution to our analysis is \citet{bontadini2026autonomy}, who combine ICIO-AMNE tables with bilateral output-by-owner information to compare geographical and ownership-based measures of international production dependence. Their findings demonstrate that attributing production to the country of ultimate control rather than to its geographical location can substantially alter the measured distribution of international sourcing and supplier positions. Their analysis, however, focuses on aggregate ownership shares, regional sourcing patterns, and countries' contributions to globally supplied value added. It therefore leaves open the question of whether ownership attribution also changes the underlying network structure of international production relationships.

Our paper addresses this question by combining the network perspective on global value chains with the distinction between geographical production and ultimate corporate control. Focusing on the production chain activated by final demand for electronics, we construct and compare two representations of international production linkages: one based on the geographical location of production and the other on the country of ultimate control. We investigate whether this change in attribution affects countries' network positions, the concentration of production relationships, and the formation of communities. The contribution is therefore not limited to measuring how much value added is associated with different countries, but extends to examining how international production dependencies are organized. In particular, the analysis investigates whether geographical diversification of production relationships also corresponds to diversification across countries of ultimate corporate control. 

\section{Data}
\label{sec:data}

We study the production chain serving final demand for the electronics sector, defined as ISIC Rev.~4 division C26 (computer, electronic and optical products), which includes semiconductors. The sector is research-intensive and supplies technologies used across the whole economy: semiconductors are a standard example of a general-purpose technology \citep{bresnahan1995general}. In semiconductor production, unit costs also fall with cumulative output, as firms learn by doing, and firms learn about three times more from their own cumulative production than from that of other firms \citep{irwin1994learning}, which tends to reward early, large-scale producers.

The electronics sector is characterised by long, multi-stage value chains and provides critical inputs to strategic industries, including telecommunications, automotive and defence. Several stages of the semiconductor chain are highly concentrated in a single region \citep{varas2021strengthening}, creating potential chokepoints and strategic dependencies. Moreover, patents, technical standards and chip architectures shape the rules that other producers have to follow, which makes the identity of the ultimate owner particularly relevant. We do not, however, observe how control is
exercised: our measure captures ownership, not decision-making power. These features make electronics a natural setting for comparing the location of production with the location of ownership.

Our empirical setting combines two files of the OECD Analytical AMNE database \citep{oecd2026amne}. The first contains the annual inter-country input--output tables, which cover 81 country codes (80 economies and a rest-of-the-world aggregate) and 41 industries (ISIC Rev.~4) over 2000--2023. Each country--industry is split into two nodes, one for domestically owned production ($D$) and one for foreign-owned production ($F$), so that the system has $N=81\times 41\times 2=6{,}642$ nodes. For each year, the tables report intermediate transactions between nodes ($Z$), final demand, gross output and value added. They show how much of the production of a country--industry is foreign owned, and what it buys and sells, but not \emph{where} the foreign owners are located.
The second file supplies this information: for each year, host country and industry, it allocates gross output across the countries of the ultimate owner. The two files are linked through an assumption: the transactions of a foreign-owned node are distributed across owner countries in proportion to their shares in gross output. Ownership is therefore \emph{modelled} at the level of the country--industry, not observed transaction by transaction. 

\subsection{Construction of the two networks}
\label{sec:construction}

Let $i=(h,s,o)$ index a node, with host country $h$, industry $s$ and ownership type $o\in\{D,F\}$. The set of nodes includes all countries, industries and ownership types in the system. Electronics (ISIC Rev.~4 C26) defines the final-demand target of the analysis, rather than the sectoral boundary of the network.

Let $\mathbf{f}^{E}$ denote the vector of final demand for electronics products, defined over all $N$ nodes and with non-zero entries only for electronics nodes ($s=\text{C26}$). Let $A$ be the input coefficient matrix for the full system, where $a_{ij}$ is the amount of input supplied by node $i$ and required to produce one unit of output at node $j$. The output required, directly and indirectly, to satisfy final demand for electronics is
\begin{equation}
	\mathbf{x}^{E}=(I-A)^{-1}\mathbf{f}^{E}.
	\label{eq:xe}
\end{equation}
The vector $\mathbf{x}^{E}$ therefore covers all country--industry--ownership nodes, including non-electronics nodes whose production is required, directly or indirectly, along the electronics-related production chain.

We use this output vector to reconstruct the intermediate input flows associated with the production activated by final demand for electronics. Define
\begin{equation}
	Z^{E}=A\,\operatorname{diag}(\mathbf{x}^{E}), \qquad z^{E}_{ij}=a_{ij}x^{E}_{j}.
	\label{eq:ze}
\end{equation}
Thus, $z^{E}_{ij}$ is the intermediate input supplied by node $i$ and used by node $j$ in the production required to satisfy world final demand for electronics. $Z^{E}$ is an $N\times N$ matrix and includes all countries and industries; the superscript $E$ identifies the final-demand target that activates the production system, not a restriction of the network to electronics nodes.

To express these intermediate flows in terms of the direct value added of the supplying nodes, we weight each flow by the value-added coefficient of its supplier. Weighting by value added avoids measuring the importance of a link by gross values, which include the value of inputs purchased upstream. Let $VA_i$ denote value added and $q_i$ gross output at node $i$, and define
\begin{equation}
\nu_i=\frac{VA_i}{q_i}.
	\label{eq:va_coeff}
\end{equation}
The value-added-weighted matrix is then
\begin{equation}
	\widehat Z^{E}=\operatorname{diag}(\boldsymbol{\nu})Z^{E},
	\label{eq:zhate}
\end{equation}
or, element by element, $\widehat z^{E}_{ij}=\nu_i z^{E}_{ij}$. The weighting is therefore attached to the supplying node $i$, rather than to the using node $j$.

Computations are carried out at the node level, and the ownership-type dimension is then aggregated out, so that the nodes of both networks are countries ($n=81$).

\paragraph{Production Network.}
Let $H\in\{0,1\}^{N\times n}$ map each node to its host country ($H_{ic}=1$ if node $i$ is located in $c$). The Production Network is
\begin{equation}
	W^{loc} \;=\; H^{\top} \widehat Z^{E} H .
	\label{eq:wloc}
\end{equation}
The entry $W^{loc}_{ab}$ is the value-added-weighted amount of intermediate inputs flowing from suppliers located in country $a$ to production located in country $b$, regardless of who owns the firms.

\paragraph{Ownership Network.}
For host $h$, industry $s$ and owner country $c\neq h$, let $y_{hsc}$ be the output owned from $c$. The conditional shares of foreign ownership are
\begin{equation}
	\omega_{hsc} \;=\; \frac{y_{hsc}}{\sum_{c'\neq h} y_{hsc'}},\qquad c\neq h .
	\label{eq:omega}
\end{equation}
The node-to-owner matrix $C\in[0,1]^{N\times n}$ is defined by $C_{ic}=1$ if $o=D$ and $c=h$; $C_{ic}=\omega_{hsc}$ if $o=F$ and $c\neq h$; and $C_{ic}=0$ otherwise.
Where owner information is missing, the node is assigned to its host country, so that every row of $C$ sums to one. The Ownership Network reallocates \emph{both} ends of each edge:
\begin{equation}
	W^{own} \;=\; C^{\top} \widehat Z^{E} C .
	\label{eq:wown}
\end{equation}
The entry $W^{own}_{ab}$ is the value-added-weighted amount of intermediate inputs flowing from production owned by entities in country $a$ to production owned by entities in country $b$. A plant in Vietnam owned through a Dutch holding by a US group is thus assigned to the United States, not to Vietnam or the Netherlands.

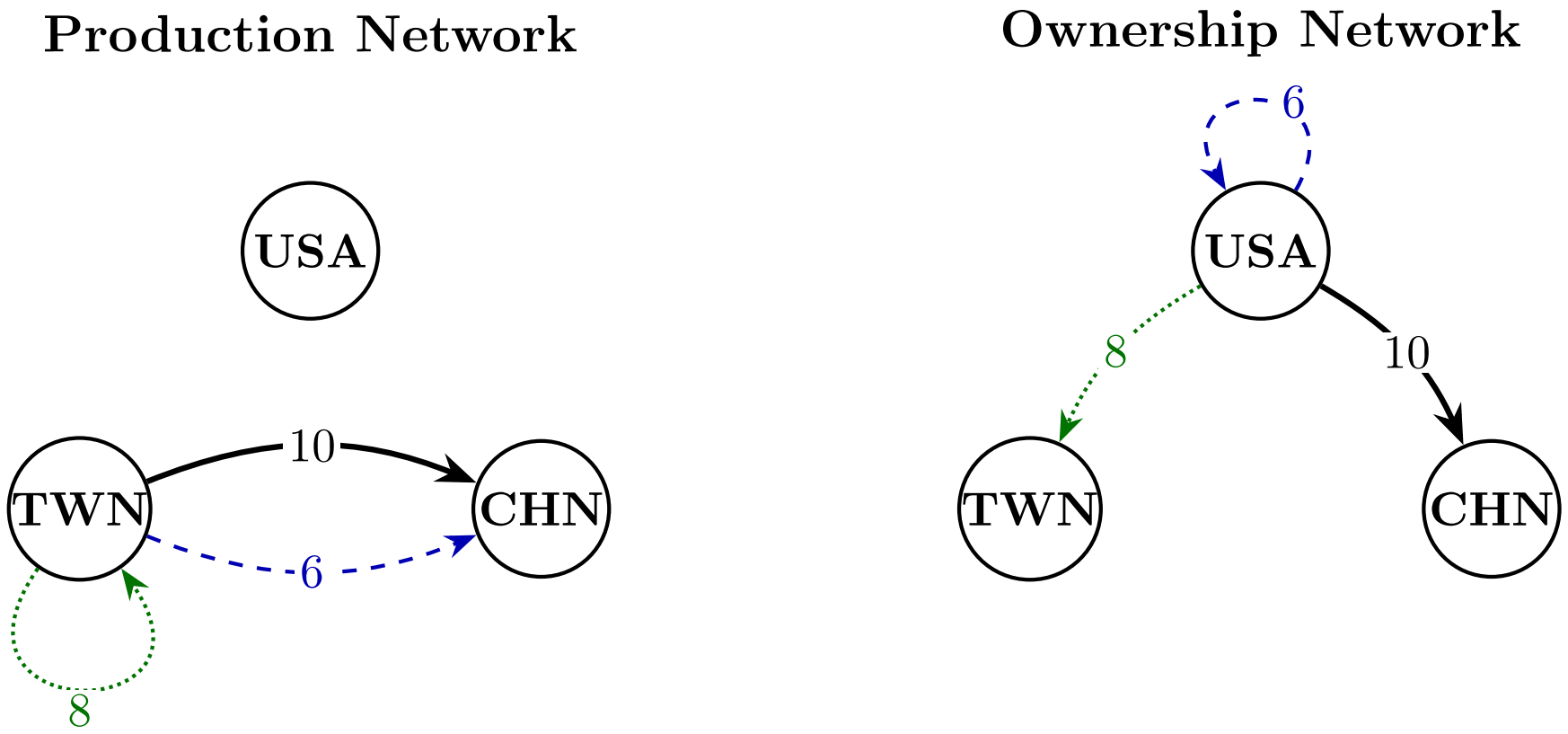
\begin{figure}[htbp]
	\centering
	\begin{tikzpicture}[>={Stealth},
		nd/.style={circle,draw,thick,minimum size=1cm,inner sep=0pt,font=\footnotesize\bfseries},
		lab/.style={font=\footnotesize,fill=white,inner sep=1pt},
		fa/.style={->,very thick},
		fb/.style={->,thick,dashed,blue!70!black},
		fc/.style={->,thick,densely dotted,green!45!black}]
		\begin{scope}
			\node[font=\small\bfseries] at (0,3.5) {Production Network};
			\node[nd] (T) at (-1.7,0)  {TWN};
			\node[nd] (C) at (1.7,0)   {CHN};
			\node[nd] (U) at (0,1.9)   {USA};
			\draw[fa] (T) to[bend left=22]  node[lab] {10} (C);
			\draw[fb] (T) to[bend right=22] node[lab] {6}  (C);
			\draw[fc] (T) to[out=235,in=305,looseness=6] node[lab,below] {8} (T);
		\end{scope}
		\begin{scope}[xshift=7cm]
			\node[font=\small\bfseries] at (0,3.5) {Ownership Network};
			\node[nd] (T) at (-1.7,0)  {TWN};
			\node[nd] (C) at (1.7,0)   {CHN};
			\node[nd] (U) at (0,1.9)   {USA};
			\draw[fa] (U) to[bend left=18]  node[lab] {10} (C);
			\draw[fc] (U) to[bend right=18] node[lab] {8}  (T);
			\draw[fb] (U) to[out=60,in=120,looseness=5] node[lab,right=3pt] {6} (U);
		\end{scope}
	\end{tikzpicture}
	\caption{The same flows under the two assignment rules (stylised example). \\
		\scriptsize {Note: Each
		line style identifies one flow in both panels. Owners (supplier $\to$ user):
		solid, US $\to$ China; dashed, US $\to$ US; dotted, US $\to$ Taiwan.}}
	\label{fig:rewiring}
\end{figure}

\paragraph{An example.}
Figure~\ref{fig:rewiring} illustrates the reassignment with three countries and
stylised values. Three flows originate in plants located in Taiwan and owned by a
US firm: 10 units go to Chinese-owned users in China, 6 units to US-owned users in
China, and 8 units to Taiwanese-owned users in Taiwan. In the Production Network
all three start in Taiwan; in the Ownership Network all three start in the United
States. With countries ordered as (TWN, CHN, USA),
\begin{equation*}
	W^{loc}=\begin{pmatrix} 8 & 16 & 0\\ 0 & 0 & 0\\ 0 & 0 & 0\end{pmatrix},
	\qquad
	W^{own}=\begin{pmatrix} 0 & 0 & 0\\ 0 & 0 & 0\\ 8 & 10 & 6\end{pmatrix}.
\end{equation*}
Total weight is 24 in both cases. The domestic Taiwanese flow becomes a link from
the United States to Taiwan, while part of the flow from Taiwan to China becomes
internal to the United States, that is, a self-loop.
The reassignment therefore moves flows both off and onto the diagonal; this
matters for centrality measures computed without self-loops.

Since the rows of $H$ and $C$ sum to one, both networks have the same total weight, $\mathbf{1}^{\top}W^{loc}\mathbf{1}=\mathbf{1}^{\top}W^{own}\mathbf{1}$, and the same nodes. The only difference is the assignment rule.

The quality of the ownership information is heterogeneous across countries, so results for small and non-OECD economies should be read with caution. Ownership is attributed according to majority control by the ultimate owner, which disregards minority stakes and shared control. Finally, the proportionality assumption that links the two files cannot capture differences in sourcing between affiliates of
different owner countries operating in the same host and industry.

\section{Methodology}
\label{sec:method}

We analyze the Production and the Ownership Network with the same set of measures, so that any difference in the results reflects the assignment rule and not the choice of the indicator. We report the full panel 2000--2023 and focus on three years, 2000, 2012 and 2023, the middle one chosen after the global financial crisis. Technical details are in Appendix~\ref{app:method}.

\paragraph{Centrality.}
Our main measure is PageRank, computed on the raw flows with damping factor $d=0.85$. Let $W_{ij}$ be the flow from country $i$ to country $j$. The PageRank of country $i$ solves
\begin{equation}
	r_i \;=\; \frac{1-d}{n} \;+\; d\sum_{j\neq i} r_j\,\frac{W_{ji}}{\sum_{k\neq j}W_{jk}},
	\label{eq:pr}
\end{equation}
where $n$ is the number of nodes. A country ranks high when it receives large flows from countries that are themselves highly ranked. In our data PageRank is closely related to in-strength (Spearman correlation between 0.99 and 1.00), but it also accounts for the position of the suppliers.

At this point two remarks are in order. First, Eq.~\eqref{eq:pr} excludes self-loops, that is, the diagonal of $W$, so that centrality reflects cross-border relations only. Second, this choice is not neutral for the comparison. The diagonal accounts for between 75 and 83 percent of the total weight in the Production Network (76 percent in 2023) but only for between 51 and 66 percent in the Ownership Network (52 percent in 2023), since the reassignment of flows moves weight onto and off the diagonal. In the Ownership Network, moreover, the diagonal contains flows between plants owned from the same country but located in different places; excluding them leaves out part of the structure that ownership makes visible. We therefore treat our baseline as conservative.

\paragraph{Concentration and divergence.}
We measure concentration with the share of the top ten countries in total PageRank and with the Herfindahl--Hirschman index of PageRank values. We compare the two rankings year by year with the Spearman rank correlation between $r^{loc}$ and $r^{own}$, and we follow the turnover of the top-$K$ countries over time.

\paragraph{Paths, intermediation and communities.}
Because both networks are essentially complete, unweighted path measures are uninformative, and we work with weighted shortest paths and betweenness centrality (Appendix~\ref{app:method}). Communities are detected with the Louvain algorithm on the symmetrized network $\max(W,W^{\top})$. We also compare the length of supply chains and the trophic levels of countries (Appendix~\ref{app:method}). 


\section{Results}\label{sec:res}
We begin with the basic features of the two networks. In every year they are defined on the same 81 nodes and carry the same total weight, which rises from 681 billion USD in 2000 to 1.23 trillion in 2023, with declines in 2001--2002, 2009, 2012--2016, 2019--2020 and 2023. Both networks are essentially complete: in the Production Network between 99.4 and 99.97 percent of the off-diagonal pairs of countries record a positive flow, and in the Ownership Network all of them do. The two networks differ in the weight they place on the diagonal. Domestic flows account for between 75 and 83 percent of total weight in the Production Network (82 percent in 2000, 76 percent in 2023) and for between 51 and 66 percent in the Ownership Network (65 percent in 2000, 52 percent in 2023). Attributing flows to their owners thus turns a larger share of the system into cross-country links, and the gap between the two networks in this respect widens over time, from 17 percentage points in 2000 to 24 in 2023.

\begin{figure}[htbp]
	\centering
	\includegraphics[width=0.8\textwidth]{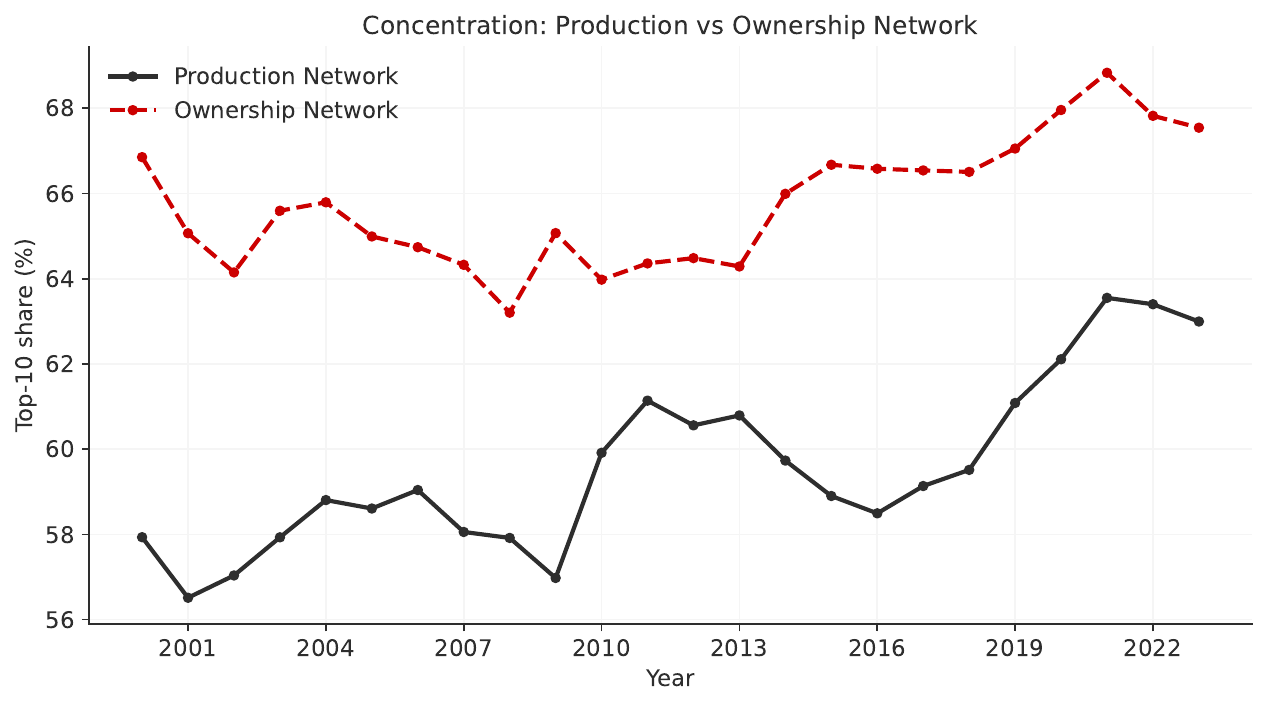}
	\caption{Concentration of PageRank in the Production and Ownership Networks}
	\label{fig:conc}
	\fignote{Note: Share of total PageRank held by the ten countries with the highest PageRank in each network and year. PageRank is computed on raw flows, with damping factor 0.85 and without self-loops.}
\end{figure}

Turning to concentration, Figure~\ref{fig:conc} reports the share of total PageRank held by the ten most central countries. The Ownership Network is more concentrated than the Production Network in every year, although the gap narrows. The top-10 share of the Production Network rises from 0.58 in 2000 to 0.63 in 2023, while that of the Ownership Network fluctuates between 0.63 and 0.69 over the whole period, so that the gap falls from 0.09 to 0.05. The Herfindahl--Hirschman index of PageRank values leads to the same conclusion until 2018 (in 2000 it is 0.082 in the Ownership Network and 0.049 in the Production Network), but the two series cross in 2019 and in 2023 the index is higher for production (0.072) than for ownership (0.068). The two indicators therefore agree that ownership is more concentrated in the early years, and disagree on the most recent ones. Part of the change reflects the rise of China, whose share of PageRank in the Production Network grows from 5.5 percent in 2000 to 22.3 percent in 2023, against 16.5 percent in the Ownership Network. In the most recent years, therefore, concentration in the Production Network reflects to a larger extent the weight of a single economy, whereas in the Ownership Network centrality is shared more among a group of leading countries.

\begin{figure}[htbp]
	\centering
	\includegraphics[width=0.48\textwidth]{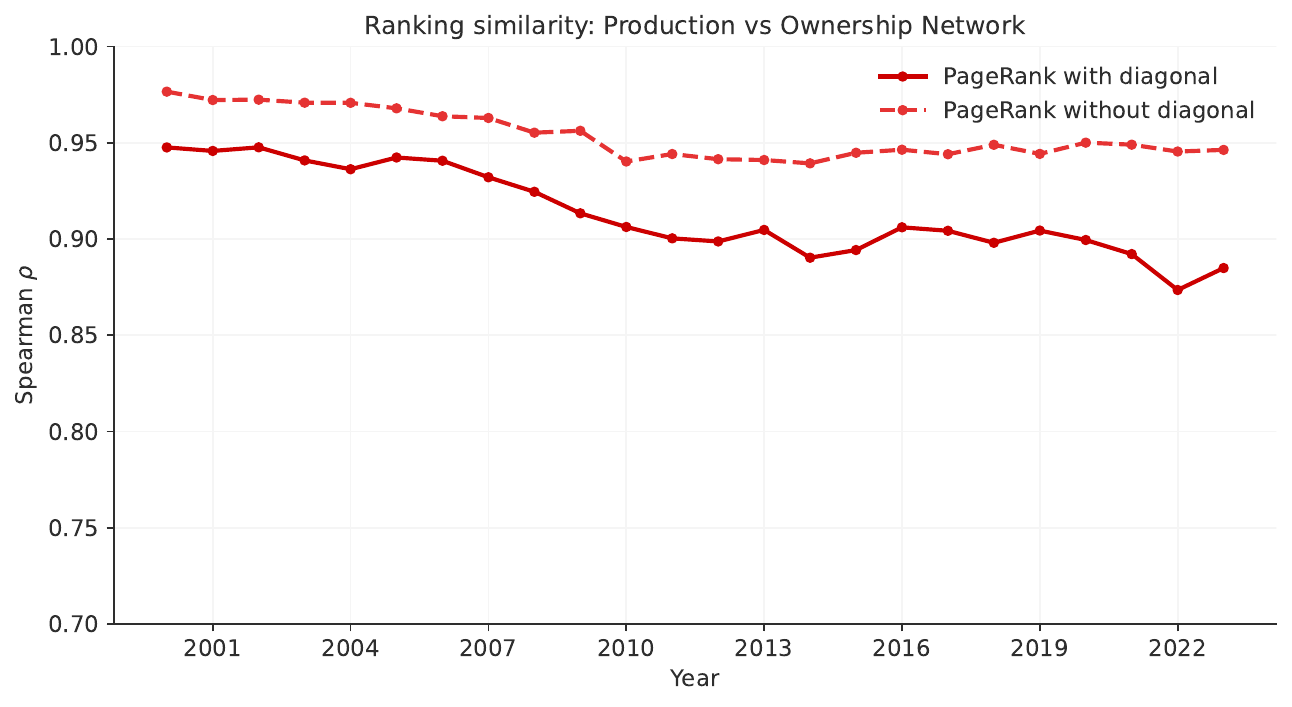}
	\includegraphics[width=0.48\textwidth]{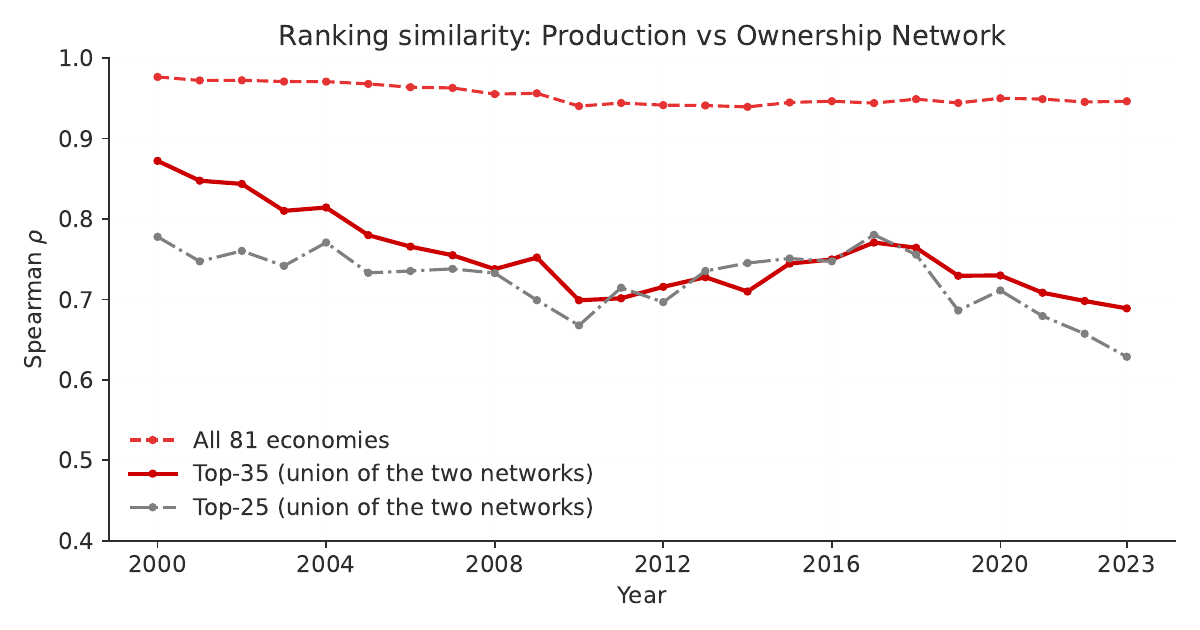}
	\caption{Similarity of the Production and Ownership rankings}
	\label{fig:spearman}
	\fignote{Note: Spearman rank correlation between the PageRank of the Production Network and that of the Ownership Network. Left: all 81 nodes, with and without self-loops (diagonal). Right: countries ranking in the top 25 or in the top 35 of at least one of the two networks. PageRank is computed on raw flows, with damping factor 0.85 and without self-loops.}
\end{figure}

We next ask how similar the two rankings are. Figure~\ref{fig:spearman} reports the Spearman rank correlation between the PageRank of the Production Network and that of the Ownership Network. Over the full sample of 81 nodes the correlation is high throughout, but it falls from 0.98 in 2000 to 0.94 around 2010--2014 and stays between 0.94 and 0.95 afterwards (0.946 in 2023). When self-loops are included, the correlation is lower in every year (0.95 in 2000, 0.90 in 2012, 0.88 in 2023). A high correlation on the full sample, however, says little about the top of the ranking, which is where the comparison matters most. Restricting the sample to the countries that rank in the top 25 or in the top 35 of at least one network, the correlation falls from 0.78 and 0.87 in 2000 to 0.63 and 0.69 in 2023, the lowest values of the period. The decline is not monotone: both series reach a first minimum around 2010 (0.67 and 0.70), recover until 2017 (0.78 and 0.77) and then fall again. The divergence between the two rankings is therefore concentrated among the most central countries, while over the full sample the correlation remains high.

\begin{figure}[htbp]
	\centering
	\includegraphics[width=0.8\textwidth]{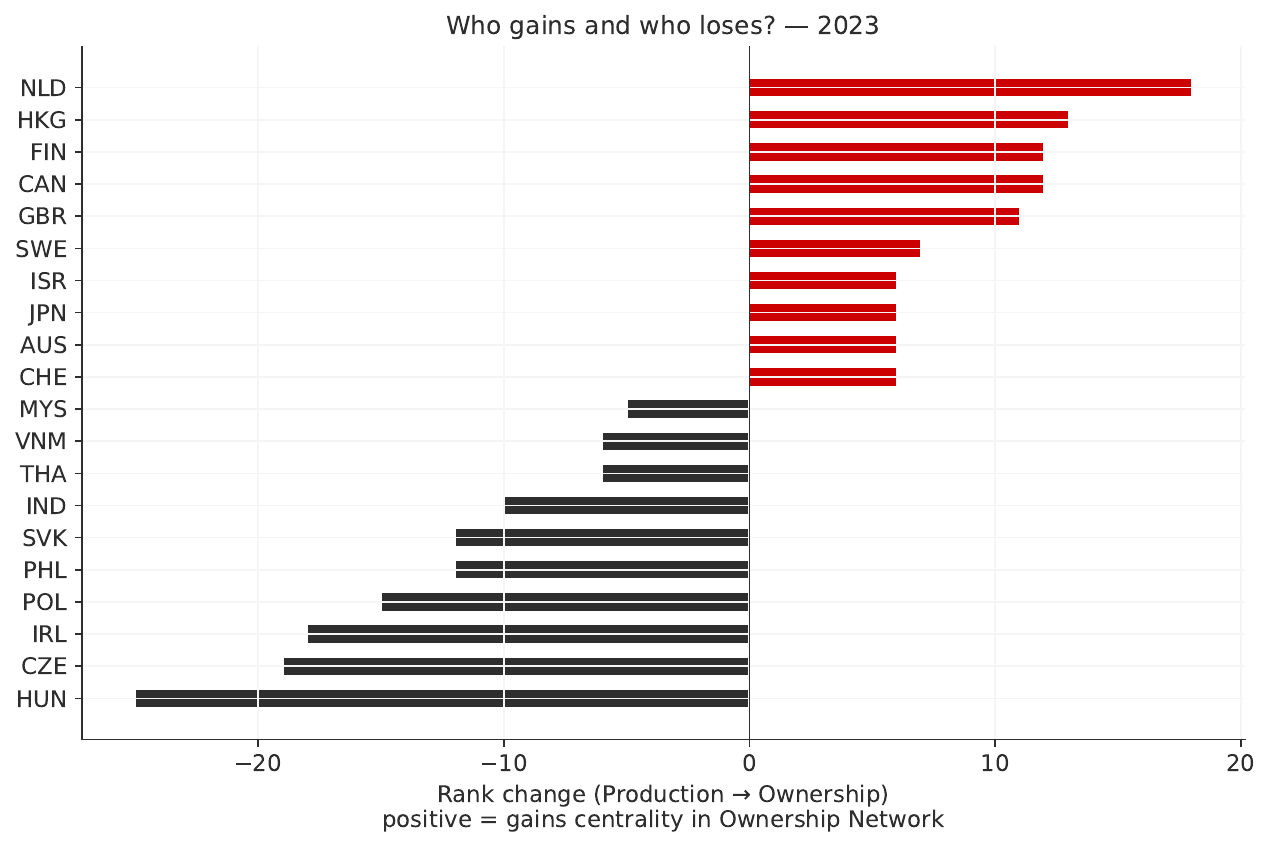}
	\caption{Rank change from Production to Ownership, 2023}
	\label{fig:shifts}
	\fignote{Note: Difference between the rank of each country in the Production Network and its rank in the Ownership Network, based on PageRank. Positive values indicate a more central position as owner than as producer.}
\end{figure}

\begin{figure}[htbp]
	\centering
	\includegraphics[width=\textwidth]{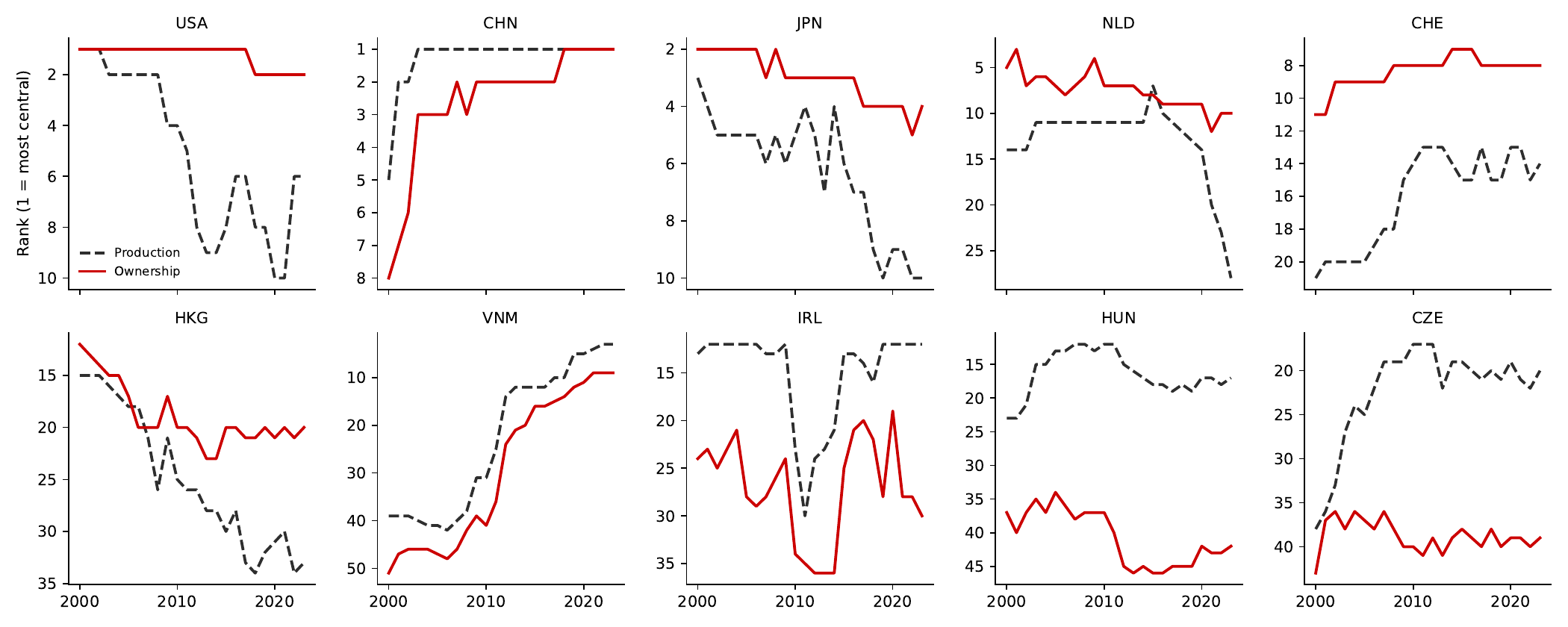}
	\caption{Rank in the Production and in the Ownership Network, selected countries}
	\label{fig:paths}
	\fignote{Note: Rank of each country by PageRank, with 1 as the most central. Dashed lines: Production Network. Solid lines: Ownership Network.}
\end{figure}

Which countries drive this divergence? Figure~\ref{fig:shifts} compares the position of each country in the two rankings in 2023. Several economies are more central as owners than as producers: the United States rank sixth in production and second in ownership, Japan tenth and fourth, the Netherlands twenty-eighth and tenth, and Hong Kong thirty-third and twentieth. The opposite holds for Vietnam (third in production, ninth in ownership), Ireland (twelfth and thirtieth), Hungary (seventeenth and forty-second) and the Czech Republic (twentieth and thirty-ninth). A comparison between two years may hide part of the story, and Figure~\ref{fig:paths} therefore follows ten of these countries over the whole period. The United States rank first or second in ownership in every year, while their rank in production falls from first in 2000 to eighth in 2012 and to tenth in 2020, and stands at sixth in 2023. Japan loses much more ground in production (third in 2000, tenth in 2023) than in ownership (second to fourth). Vietnam is the largest mover, from thirty-ninth to third place in production and from fifty-first to ninth in ownership, but its ownership rank is lower than its production rank in every year. Some paths are not monotone. The Netherlands reach seventh place in production in 2015 and fall to twenty-eighth by 2023, while their ownership rank slides slowly from fifth to tenth. Ireland ranks twelfth or thirteenth in production in most years, with a temporary fall to between twenty-first and thirtieth in 2010--2014, while its ownership rank goes from twenty-fourth in 2000 to thirty-sixth in 2012 and back to nineteenth in 2020, before falling to thirtieth in 2023. In Hungary and the Czech Republic the gap between the two ranks is large and persistent: in 2012 and 2023 they rank between fifteenth and twentieth in production and between thirty-ninth and forty-fifth in ownership.

\begin{figure}[htbp]
	\centering
	\includegraphics[width=\textwidth]{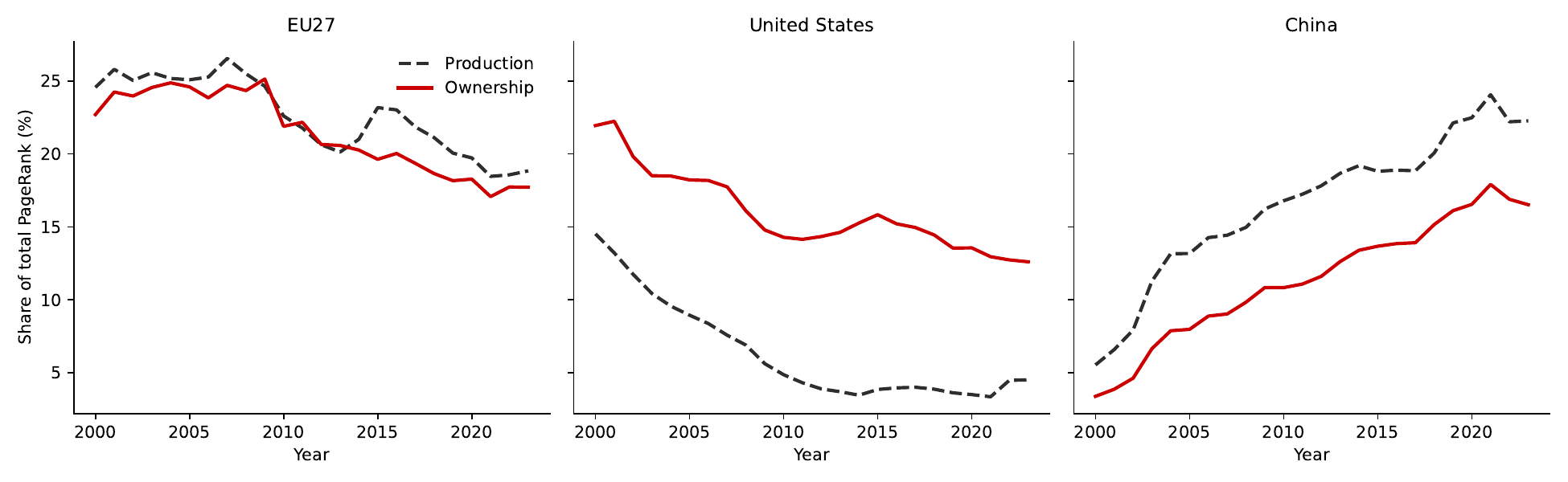}
	\caption{Share of total PageRank of the European Union, the United States and China}
	\label{fig:groups}
	\fignote{Note: Share of the sum of PageRank values held by each group. Dashed lines: Production Network. Solid lines: Ownership Network. EU27 indicates the 27 current member states, excluding the United Kingdom, with fixed composition over 2000--2023.}
\end{figure}

Figure~\ref{fig:groups} places these changes in a broader perspective by reporting the share of total PageRank held by three groups: the United States, China and the 27 current members of the European Union (the United Kingdom is excluded and the composition is kept fixed over the whole period). The United States and China are the two cases in which the assignment rule makes a large difference. In 2023 China holds 22.3 percent of PageRank in the Production Network and 16.5 percent in the Ownership Network, while the corresponding figures for the United States are 4.5 and 12.6 percent. The European Union displays a different pattern. Its share declines in both networks, from 24.6 to 18.8 percent in production and from 22.7 to 17.7 percent in ownership, and the two series coincide in 2012 (20.6 percent); the difference between the networks is 1.1 percentage points in 2023, against 8.1 for the United States and 5.7 for China. The Union as a whole is therefore about equally central as a producer and as an owner, but this similarity hides considerable heterogeneity among its members. In the Ownership Network the three largest members account for 51 percent of the PageRank of the EU27 in 2000 and 47 percent in 2023, against 37 and 36 percent in the Production Network. In 2023 Germany is the largest member in both networks, with 20 percent of the PageRank of the EU27 in production and 26 percent in ownership. The Netherlands and Finland rank much higher as owners than as producers (tenth against twenty-eighth, and nineteenth against thirty-first, among the 81 nodes), whereas Hungary, the Czech Republic, Ireland, Poland and Slovakia rank lower as owners (Hungary forty-second against seventeenth, Ireland thirtieth against twelfth). Within the European Union, then, the Ownership Network is more concentrated and its members are ordered differently from the Production Network.

\begin{figure}[htbp]
	\centering
	\includegraphics[width=0.8\textwidth]{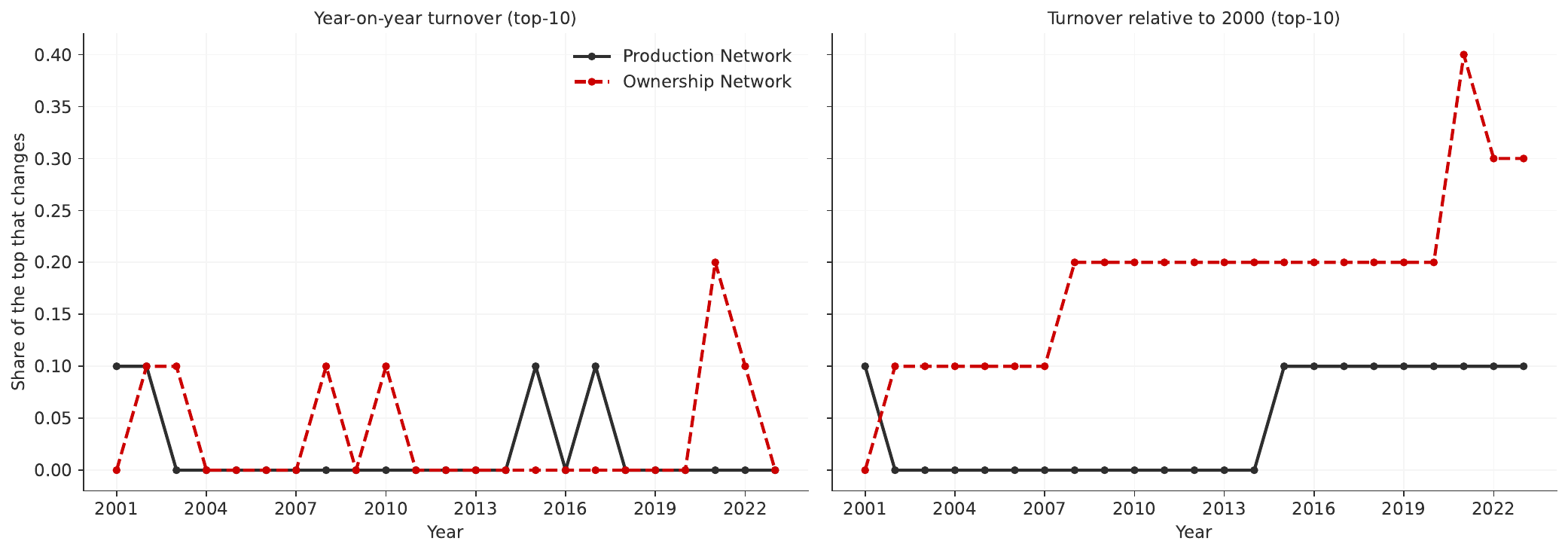}
	\caption{Turnover of the top-10 countries}
	\label{fig:turnover}
	\fignote{Note: Share of the ten countries with the highest PageRank that were not in the top ten in the previous year (year on year) or in 2000 (relative to 2000). PageRank is computed on raw flows, with damping factor 0.85 and without self-loops.}
\end{figure}

To see how stable the top of the ranking is, Figure~\ref{fig:turnover} reports the share of the ten most central countries that change, from one year to the next and relative to 2000. In the Production Network the top ten changes very little: on average 1.7 percent of the group is replaced from one year to the next, none of the ten countries of 2000 has left by 2012 and one has left by 2023. In the Ownership Network the average year-on-year change is 3.0 percent, and two of the ten countries of 2000 have left by 2012 and three by 2023. The comparison depends on the size of the group considered, however. For the top five the two networks change in the same way (one country of five by 2012 and two by 2023), while for the top twenty the Production Network changes more than the Ownership Network (six of twenty countries have left by 2012 and 2023, against one).

\begin{figure}[htbp]
	\centering
	\includegraphics[width=\textwidth]{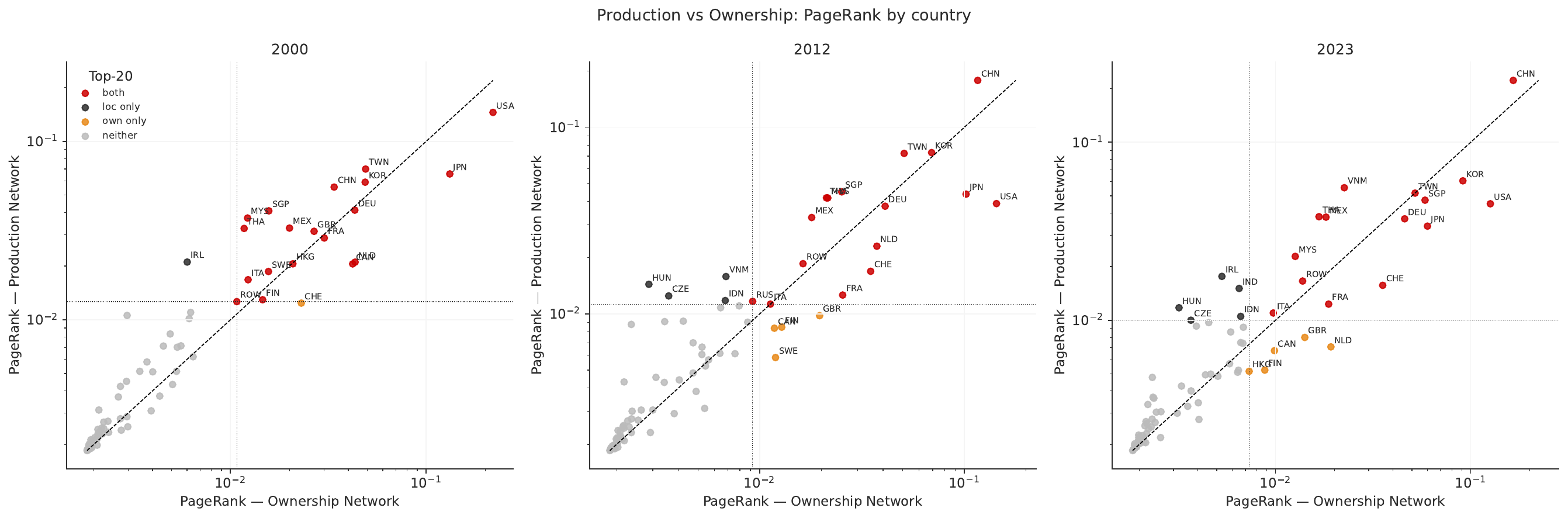}
	\caption{PageRank in the Production and in the Ownership Network}
	\label{fig:scatter}
	\fignote{Note: Each point is a country. Countries above the diagonal are more central as producers, countries below as owners. The quadrants are defined by membership of the top twenty of each network. The rest-of-the-world aggregate is included.}
\end{figure}

Figure~\ref{fig:scatter} plots the PageRank of each country in the Ownership Network against its PageRank in the Production Network and distinguishes the countries that rank in the top twenty of both networks, of only one, or of neither. In 2000 nineteen countries belong to the top twenty of both networks, Switzerland ranks in the top twenty only as an owner and Ireland only as a producer. In 2012 the number of countries in both groups falls to sixteen: Canada, Finland, the United Kingdom and Sweden are in the top twenty only in ownership, and the Czech Republic, Hungary, Indonesia and Vietnam only in production. In 2023 fifteen countries are in both groups. Canada, Finland, the United Kingdom, Hong Kong and the Netherlands are in the top twenty only in ownership, while the Czech Republic, Hungary, Indonesia, India and Ireland are in the top twenty only in production. The core of countries that are central in both networks therefore shrinks over time, and the differences between the two networks are concentrated in a small group of economies.

\begin{figure}[htbp]
	\centering
	\includegraphics[width=\textwidth]{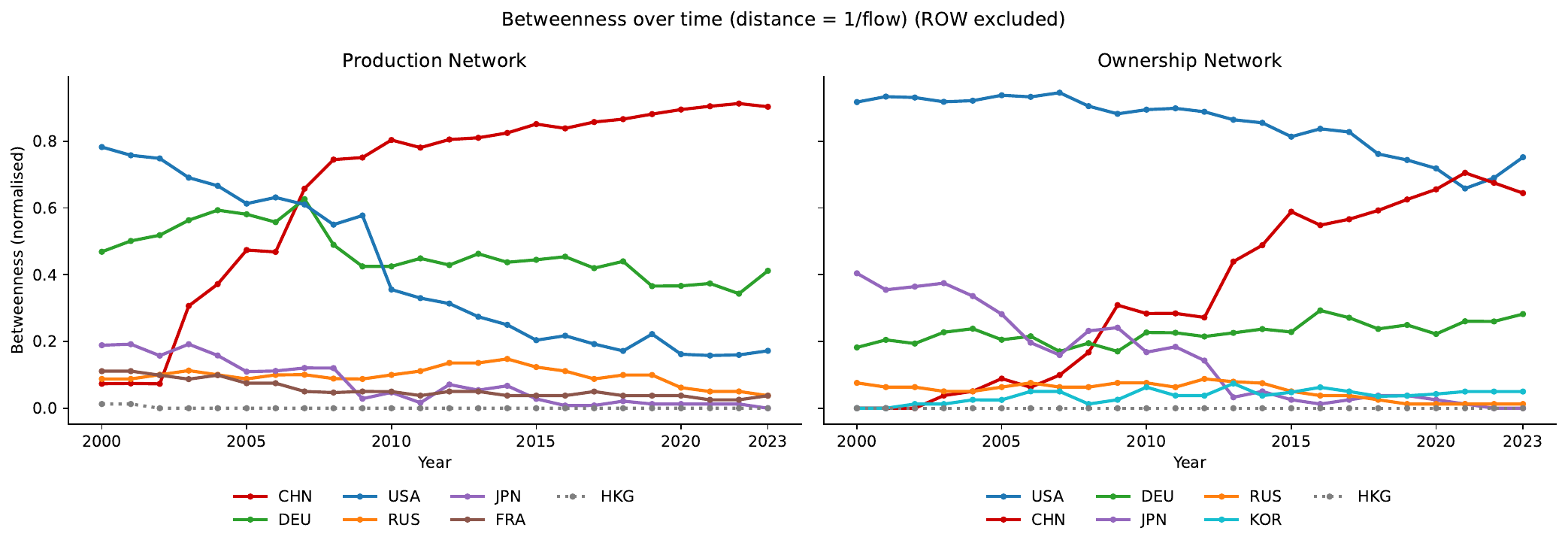}
	\caption{Betweenness centrality in the Production and Ownership Networks}
	\label{fig:betw}
\fignote{Note: Directed betweenness centrality computed on weighted shortest paths, with distance equal to the inverse of the flow. Each panel shows the six countries with the highest average betweenness over 2000--2023 in that network, plus Hong Kong. The rest-of-the-world aggregate is excluded ($n=80$).}
\end{figure}

\begin{figure}[htbp]
	\centering
	\includegraphics[width=0.3\textwidth]{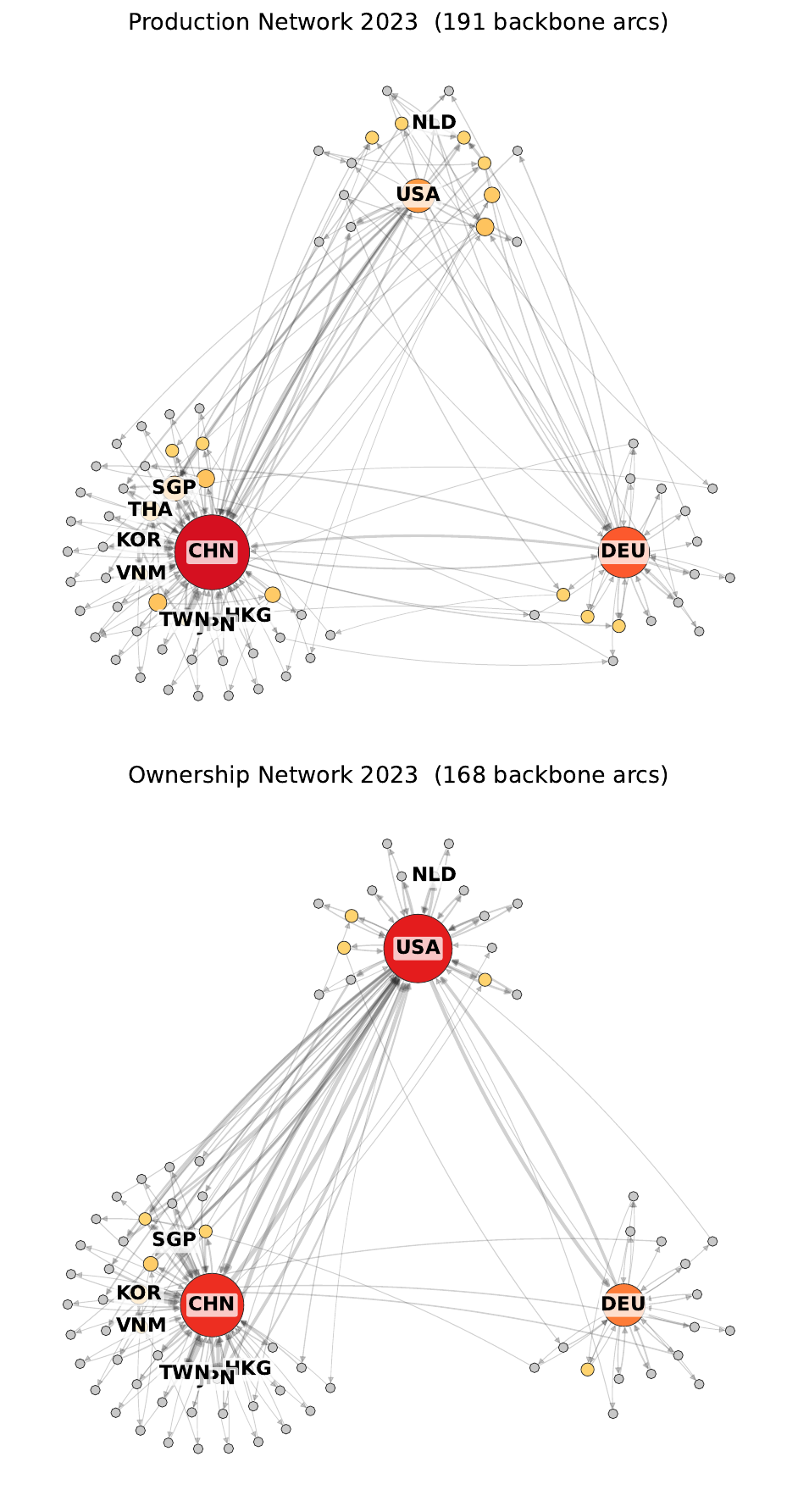}
	\caption{Metric backbone of the two networks, 2023}
	\label{fig:backbone}
\fignote{Note: Arcs lying on at least one weighted shortest path, with distance equal to the inverse of the flow. Node size is proportional to betweenness. The rest-of-the-world aggregate is excluded.}
\end{figure}

We now turn to intermediation. Betweenness centrality identifies the countries that lie on the strongest connections between other countries (Section~\ref{sec:method}), and it differs from PageRank both in meaning and in its distribution. Although the networks are essentially complete, flows are highly uneven, so that for many pairs of countries the direct arc is weak and the shortest path runs through a few large hubs. Intermediation is therefore concentrated in a small set of nodes: betweenness is different from zero for between 17 and 24 of the 80 nodes in the Production Network and between 9 and 19 in the Ownership Network, depending on the year, with no more than eight countries above 0.05 in any year. Figure~\ref{fig:betw} shows how the leading positions evolve. In 2000 the United States are the main intermediary in both networks (0.78 in production and 0.92 in ownership), followed by Germany (0.47) and Japan (0.19) in production and by Japan (0.40) and Germany (0.18) in ownership. By 2023 the picture has changed substantially. China becomes the leading intermediary in the Production Network, with a betweenness that rises from 0.07 in 2000 to 0.80 in 2012 and 0.90 in 2023, while that of the United States falls from 0.78 to 0.31 and 0.17. In the Ownership Network the United States remain first (0.75 in 2023), but China moves from zero in 2000 to 0.27 in 2012 and 0.64 in 2023, so that in 2023 only three countries, the United States, China and Germany (0.28), have a betweenness above 0.05. Germany keeps a substantial value throughout, between 0.34 and 0.63 in production and between 0.17 and 0.29 in ownership. Japan, by contrast, falls from 0.40 to 0.14 and then to zero in the Ownership Network, and from 0.19 to 0.07 and zero in the Production Network. Figure~\ref{fig:backbone} shows, for 2023, the arcs that lie on at least one shortest path, which we call the metric backbone, with the size of each node proportional to its betweenness; in both networks the backbone is organized around a small number of nodes, among which Germany. These results should be read as positions on the strongest supply routes, not as measures of control.

\begin{figure}[htbp]
	\centering
	\includegraphics[width=\textwidth]{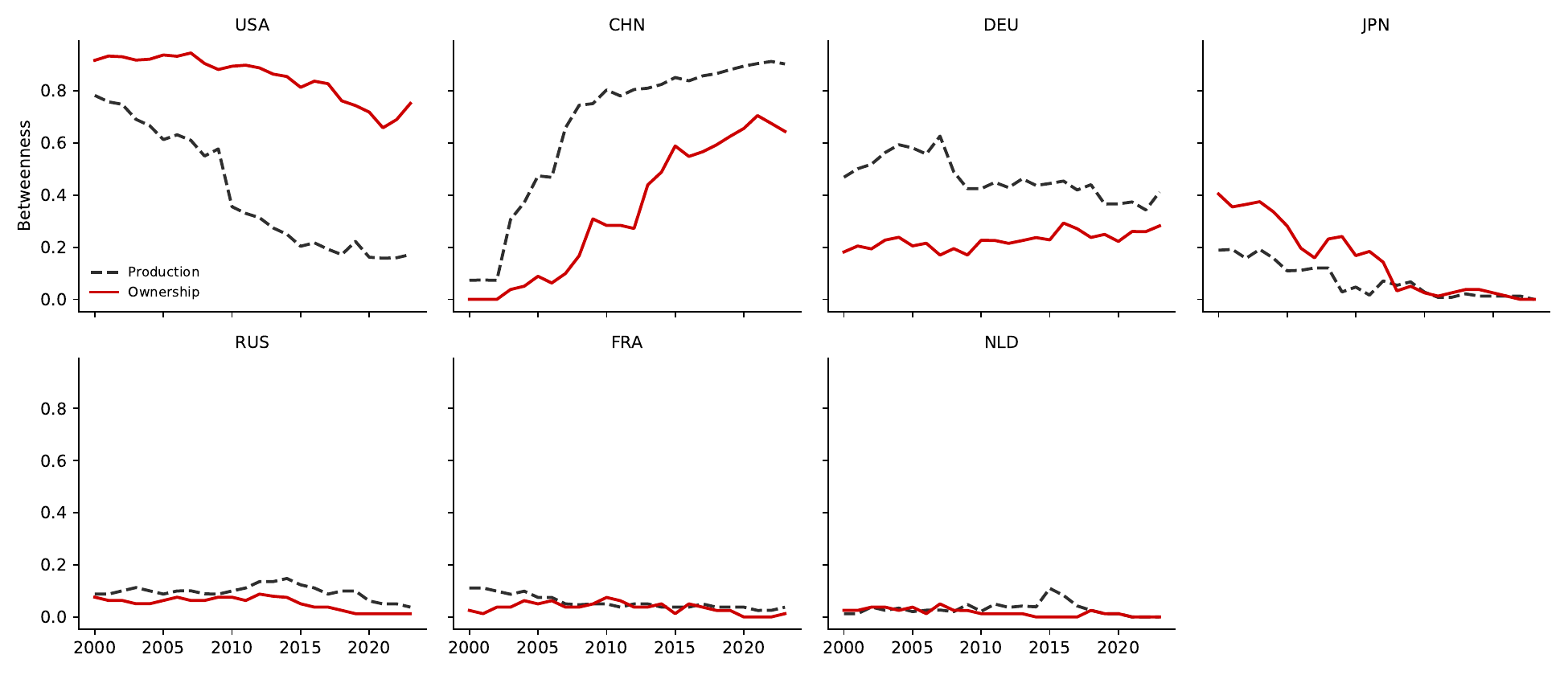}
	\caption{Betweenness of the leading countries over time}
	\label{fig:betw_paths}
	\fignote{Note: Countries whose betweenness reaches 0.10 at least once, in either network, between 2000 and 2023. Dashed lines: Production Network. Solid lines: Ownership Network. The rest-of-the-world aggregate is excluded ($n=80$).}
\end{figure}

\begin{figure}[htbp]
	\centering
	\includegraphics[width=\textwidth]{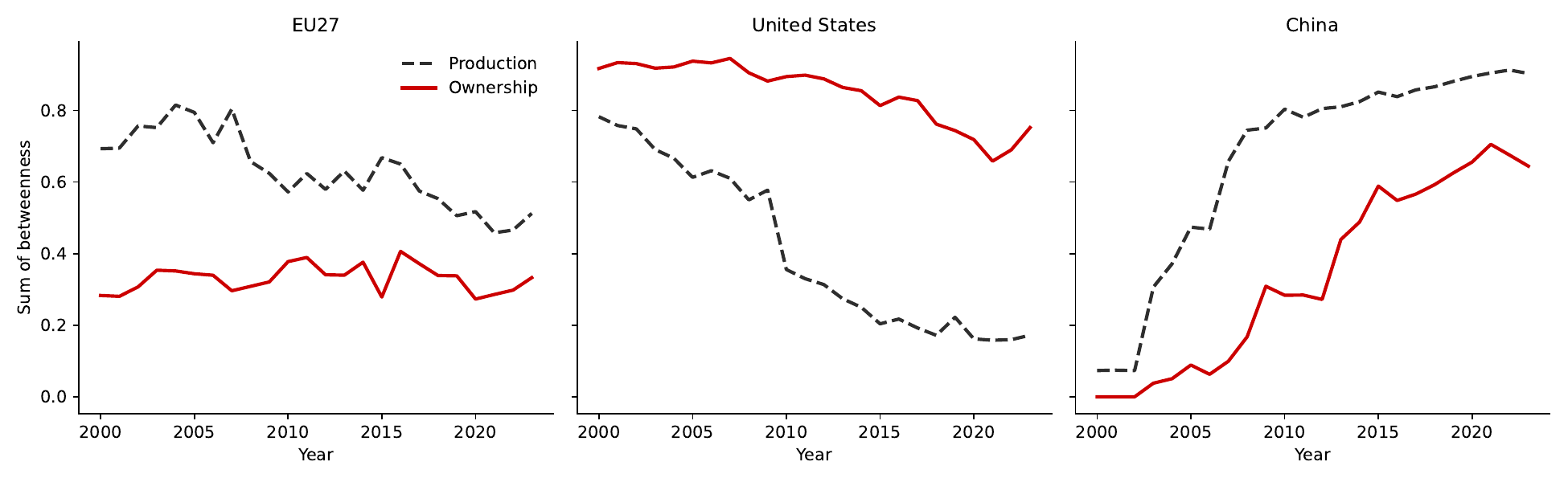}
	\caption{Betweenness of the European Union, the United States and China}
	\label{fig:betw_groups}
	\fignote{Note: Sum of the betweenness of the members of each group. Dashed lines: Production Network. Solid lines: Ownership Network. EU27 indicates the 27 current member states, excluding the United Kingdom, with fixed composition over 2000--2023.}
\end{figure}

Figure~\ref{fig:betw_paths} follows the countries whose betweenness reaches 0.10 at least once in one of the two networks. Besides the four already discussed, these are France, the Netherlands and Russia, and none of them keeps a high value. France falls from 0.11 to 0.04 in production and never exceeds 0.08 in ownership; Russia exceeds 0.10 in the Production Network in ten of the years between 2002 and 2016 (0.14 in 2012) and falls to 0.04 in 2023; the Netherlands exceed 0.10 only in the Production Network in 2015 (0.11), and are close to zero in 2000 and equal to zero in 2023. Figure~\ref{fig:betw_groups} compares the European Union, the United States and China, using the sum of the betweenness of the members of each group; since betweenness is defined for individual nodes and its total over all nodes is not fixed, this is a sum of values and not a share. The sum for the EU27 is dominated by Germany, which accounts for 0.41 of the 0.51 recorded in the Production Network in 2023 and for 0.28 of the 0.33 recorded in the Ownership Network. Excluding Germany, the remaining members contribute 0.22 in production and 0.10 in ownership in 2000, and 0.10 and 0.05 in 2023. Between 2000 and 2023 the sum for the EU27 falls in the Production Network (from 0.69 to 0.51) and rises slightly in the Ownership Network (from 0.28 to 0.33), so that the two networks come closer. The sum for the United States falls in both networks (from 0.78 to 0.17 in production and from 0.92 to 0.75 in ownership), while that of China rises (from 0.07 to 0.90 in production and from zero to 0.64 in ownership). In 2023 the Ownership Network has three countries with a betweenness above 0.05, the United States, China and Germany, and the Production Network has five, adding Singapore and Thailand.

\begin{figure}[htbp]
	\centering
	\includegraphics[width=0.8\textwidth]{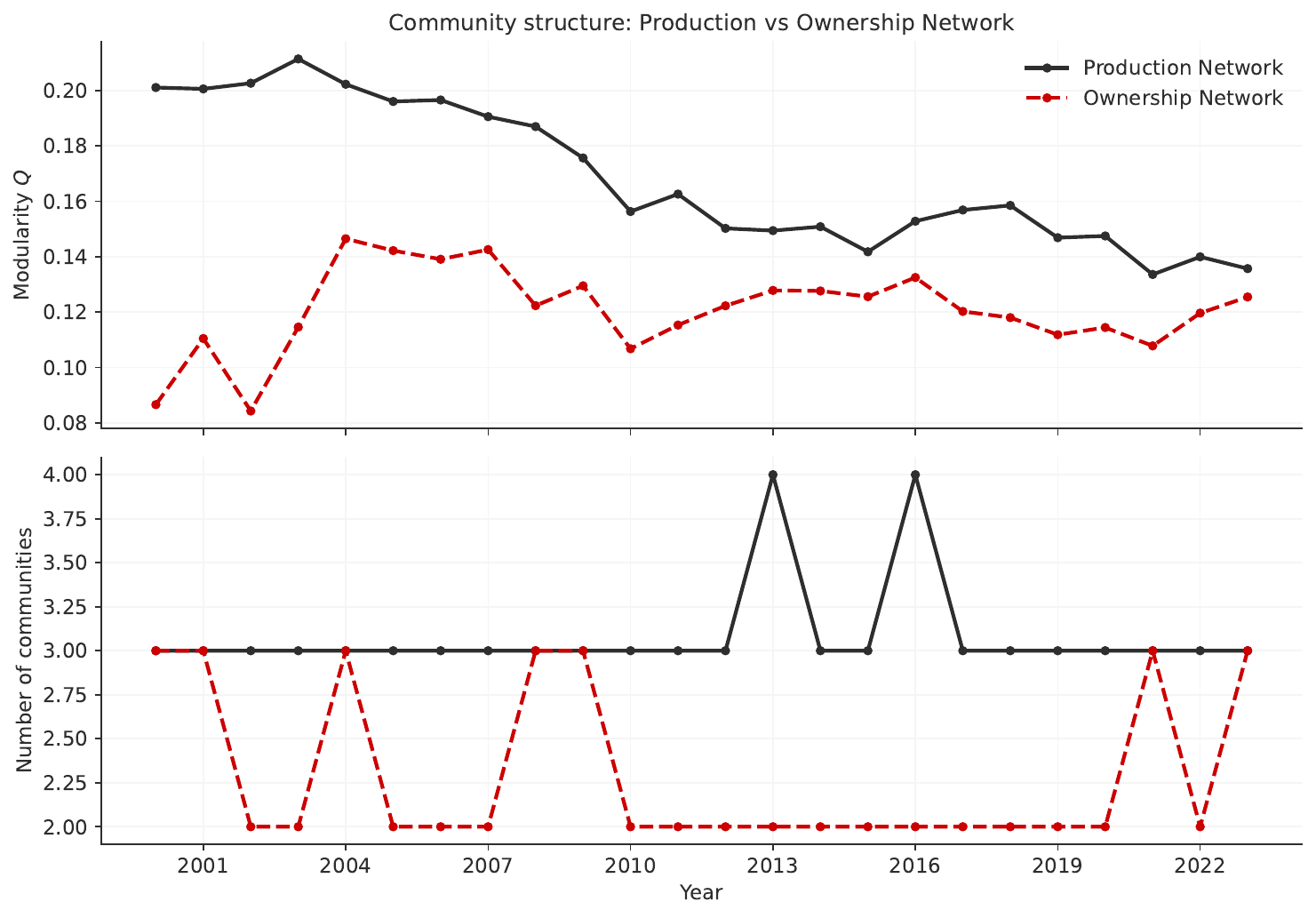}
	\caption{Modularity and number of communities in the Production and Ownership Networks}
	\label{fig:comm_summary}
	\fignote{Note: Louvain algorithm applied to the symmetrized network, defined as the maximum of the flows in the two directions. The seed of the algorithm is fixed.}
\end{figure}

\begin{figure}[htbp]
	\centering
	\includegraphics[width=0.48\textwidth]{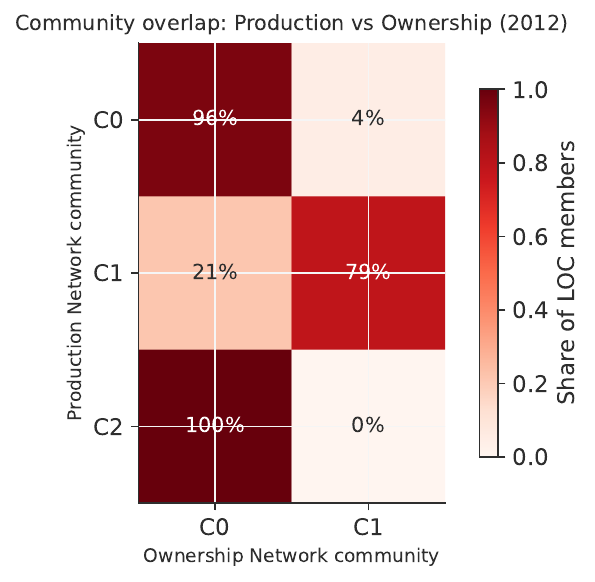}
	\includegraphics[width=0.48\textwidth]{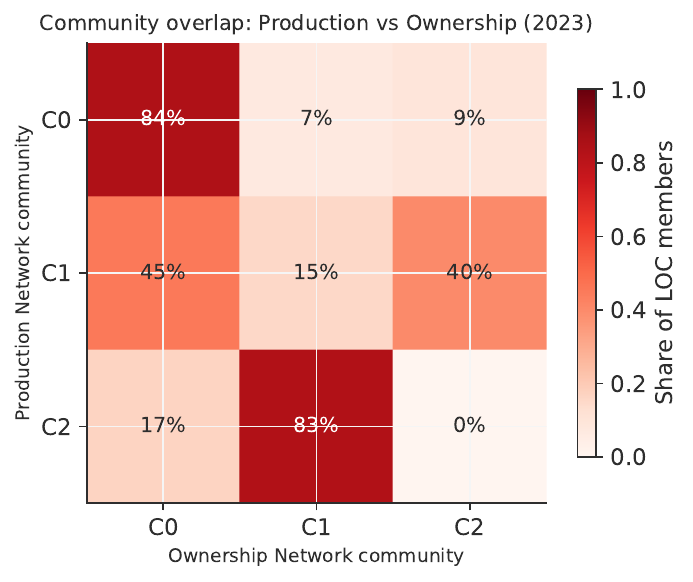}
	\caption{Communities of the Production and Ownership Networks, 2012 and 2023}
	\label{fig:comm_heat}
\fignote{Note: Left: 2012. Right: 2023. Louvain algorithm applied to the symmetrized network. Each row reports the share of the members of a Production Network community that belong to each Ownership Network community. By main members, rows are C0 Europe, C1 Asia and C2 North America in 2012, and C0 Europe, C1 the United States group and C2 the China group in 2023; columns are C0 the Western group, C1 the Asian or China group and, in 2023, C2 the group including India.}
\end{figure}

We finally ask whether the two networks differ in their community structure. Communities are detected with the Louvain algorithm on the symmetrized network (Section~\ref{sec:method}), and the evidence must be read with caution: modularity is low in both networks (Figure~\ref{fig:comm_summary}), between 0.13 and 0.21 in the Production Network and between 0.08 and 0.15 in the Ownership Network over 2000--2023. In the Production Network there are three communities in 2000 and 2012. The first is European, with the 27 members of the EU and Russia; the second groups China, Japan, Korea, Taiwan, Hong Kong, Singapore, Vietnam and India; the third is North American, with the United States, Canada and Mexico. By 2023 this structure has changed, since the United States, Canada, Mexico, Hong Kong, Singapore and India belong to the same community, while China, Japan, Korea, Taiwan, Vietnam and Russia form another. The European members stay together throughout. In the Ownership Network the United States are grouped with Europe in every year considered. In 2000 the large community contains the EU (25 of the 27 members), the United States, Canada, Mexico and Singapore, and the second community groups China, Japan, Korea, Taiwan, Hong Kong, Vietnam and India. In 2012 there are two communities: one with the EU27, the United States, Canada, Mexico, Hong Kong, Singapore and Russia, and one with China, Japan, Korea, Taiwan, Vietnam and India. In 2023 there are three. Japan has joined the community of the EU27, the United States, Canada, Mexico and Hong Kong; China, Korea, Taiwan, Singapore, Vietnam and Russia form a second one, and a small third community of twelve countries includes India. Figure~\ref{fig:comm_heat} compares the two partitions in 2012 and 2023: for each community of the Production Network, it reports the share of its members that belong to each community of the Ownership Network.

The two networks thus place the same countries differently: the United States form a community with Canada and Mexico in production (joined in 2023 by Hong Kong, Singapore and India) but belong to the European community in ownership, and Hong Kong and Singapore move across communities in different years in the two networks. 

\begin{figure}[htbp]
	\centering
	\includegraphics[width=0.8\textwidth]{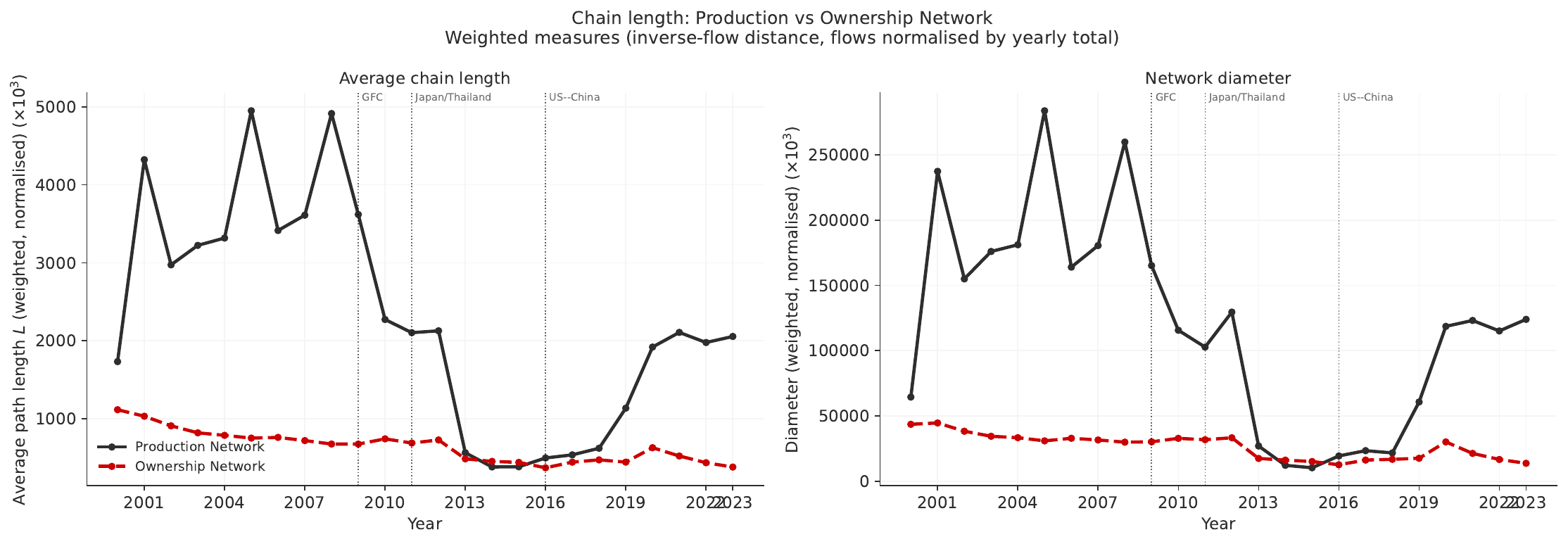}
	\caption{Weighted distance between countries in the two networks}
	\label{fig:chain}
	\fignote{Note: Average weighted distance and weighted diameter, with distance along each arc equal to the inverse of its share in total flow. Shortest paths are computed on the off-diagonal arcs.}
\end{figure}

We also compare the length of the supply chains in the two networks. Since the distance along an arc is the inverse of its share in the total flow (Appendix~\ref{app:method}), a shorter distance means a stronger direct connection. In 22 of the 24 years the average weighted distance between countries is shorter in the Ownership Network than in the Production Network (Figure~\ref{fig:chain}); the ratio between the two is 0.64 in 2000, 0.34 in 2012 and 0.18 in 2023, and the corresponding ratios for the weighted diameter are 0.68, 0.26 and 0.11. The exceptions are 2014 and 2015. The ratio is however far from stable over time: it is 0.24 in 2001, between 0.86 and 1.19 in 2013--2015 and 0.18 in 2023, and this prevents us from describing a monotone trend. 

\begin{figure}[htbp]
	\centering
	\includegraphics[width=0.8\textwidth]{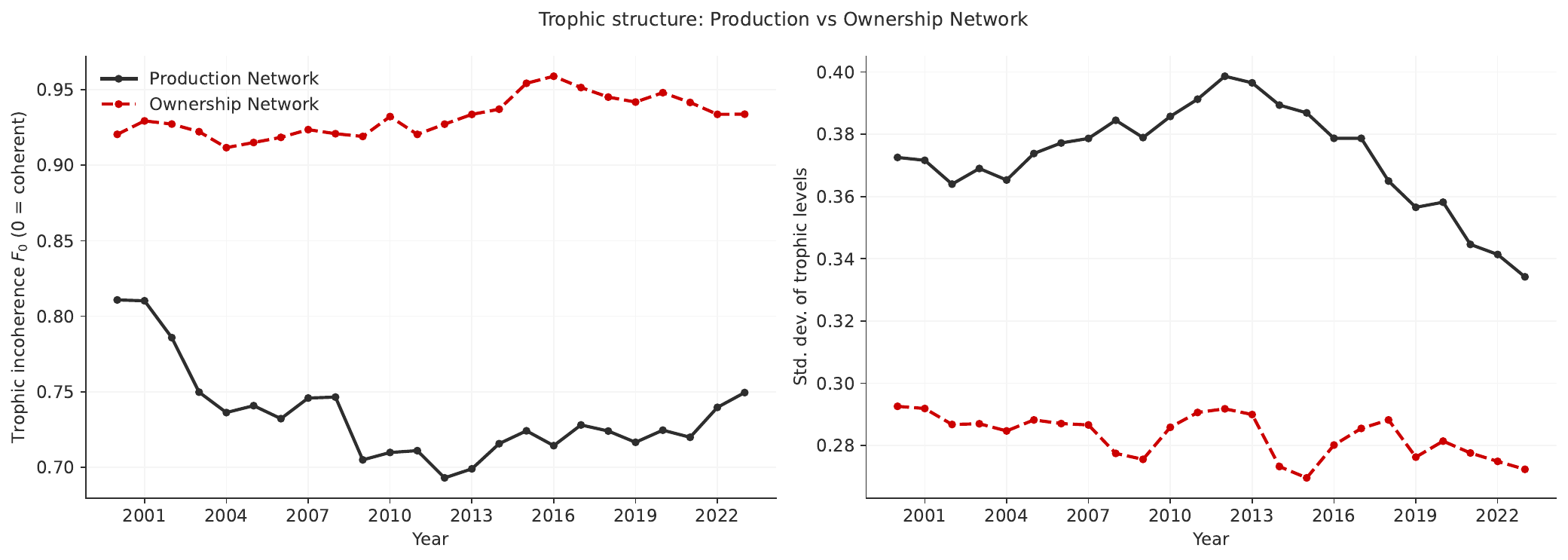}
	\caption{Trophic incoherence of the Production and Ownership Networks}
	\label{fig:troph}
	\fignote{Note: $F_0$ is the weighted mean squared deviation of the trophic difference along each arc from one. The diagonal and the rest-of-the-world aggregate are excluded.}
\end{figure}

\begin{figure}[htbp]
	\centering
	\includegraphics[width=0.6\textwidth]{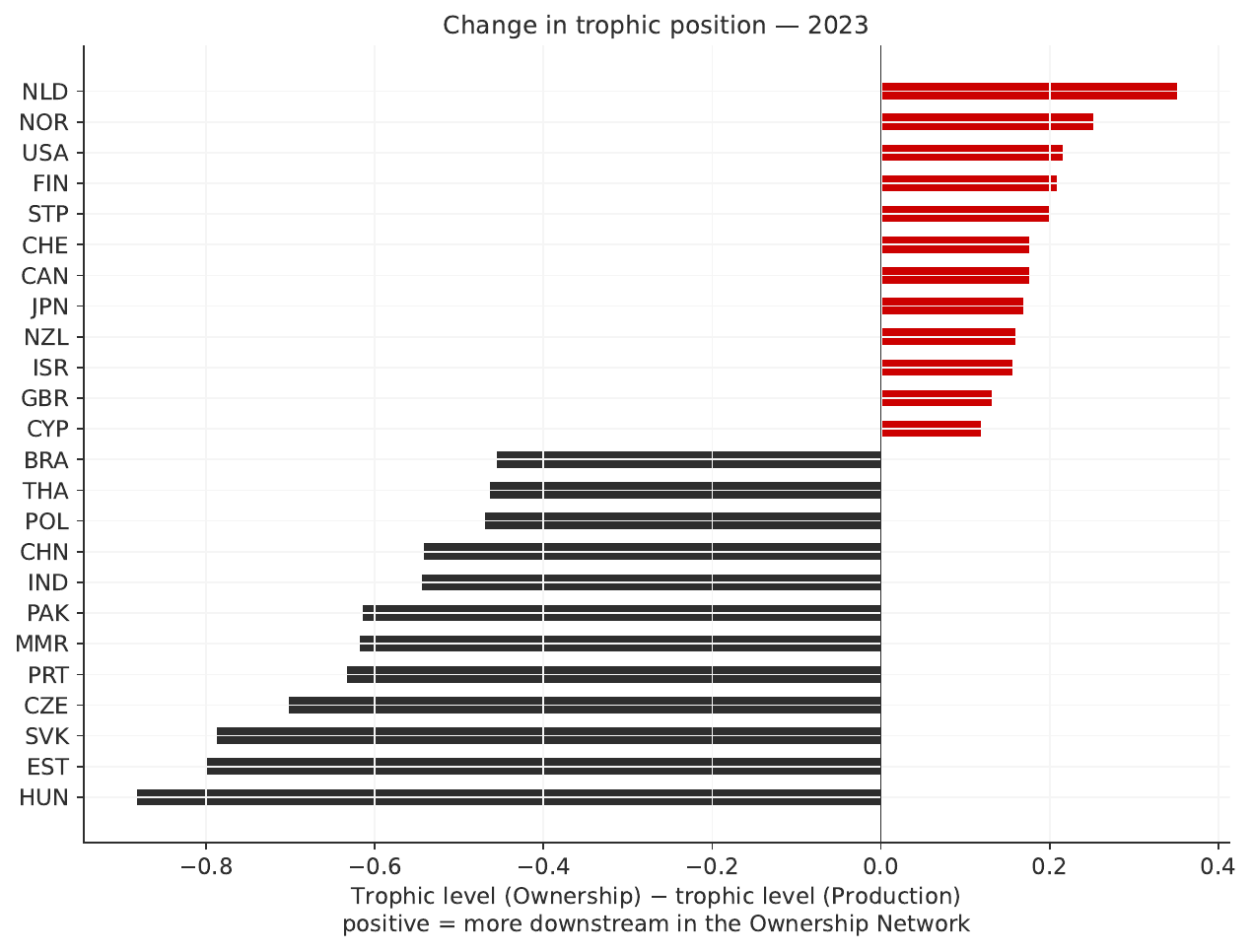}
	\caption{Change in trophic position from Production to Ownership, 2023}
	\label{fig:troph_shift}
	\fignote{Note: Difference between the trophic level of each country in the Ownership Network and in the Production Network. A negative value indicates a more upstream position when flows are attributed to owners.}
\end{figure}

A different way of ordering countries along the supply chain is provided by trophic levels (Appendix~\ref{app:method}). A country that mainly supplies value added to others has a low level and is upstream, while a country that mainly uses the inputs of others has a high level and is downstream. Trophic incoherence $F_0$ measures how far the flows are from a perfect hierarchy in which each arc climbs exactly one level (it is zero in that case; Figure~\ref{fig:troph}). It is lower in the Production Network (between 0.69 and 0.81, with 0.81 in 2000, 0.69 in 2012 and 0.75 in 2023) than in the Ownership Network (between 0.91 and 0.96, and 0.93 in 2023), so that the Ownership Network is less hierarchical. The levels are also more compressed in ownership: the standard deviation is 0.37, 0.40 and 0.33 in production in 2000, 2012 and 2023, against 0.29, 0.29 and 0.27 in ownership. The rank correlation of the levels between the two networks falls from 0.70 in 2000 to 0.67 in 2012 and 0.55 in 2023. Figure~\ref{fig:troph_shift} shows which countries change position in 2023. China moves from 2.36 in production to 1.82 in ownership, Mexico from 2.32 to 1.92, Vietnam from 2.43 to 2.03, Hungary from 2.41 to 1.52 and Ireland from 2.03 to 1.62, so that they are less downstream when production is attributed to its owners. The Netherlands (from 1.57 to 1.93), the United States (from 1.52 to 1.74) and Finland (from 2.02 to 2.23) move in the opposite direction. 

\section{Discussion and Conclusions}
\label{sec:concl}

This paper has compared two maps of the same system. We built a Production Network and an Ownership Network of the intermediate input flows, across all industries, activated by world final demand for electronics, which share the same 81 nodes and the same total weight in every year from 2000 to 2023 and differ only in the rule that assigns flows to countries, and we asked whether the two representations identify the same central countries. The analysis yields three main insights. First, the two rankings differ, and the difference is concentrated among the most central countries: over the full sample the rank correlation between the two networks declines from 0.98 in 2000 to about 0.94 in 2010--2014 and stays at that level afterwards, but among the countries in the top 25 or top 35 of at least one network it falls to 0.63 and 0.69 in 2023. Countries such as the United States, Japan and the Netherlands rank higher as owners than as producers (in 2023, for example, the United States is sixth in production and second in ownership, and the Netherlands twenty-eighth and tenth), while Vietnam, Ireland, Hungary and the Czech Republic rank lower. Second, the Ownership Network is more concentrated than the Production Network in terms of the share of PageRank held by the top ten countries in every year, but not in terms of the Herfindahl--Hirschman index after 2018, a reversal that coincides with the rise of China in production. Third, intermediation is concentrated in few countries in both networks, and the identity of these countries changes over time: China becomes the main intermediary in production and reaches a substantial value in ownership, while the betweenness of the United States falls markedly in production and remains high in ownership. The community structure is weak in both networks, but it assigns the United States to different groups: with Canada and Mexico in production and with Europe in ownership. Chains are shorter in the Ownership Network in 22 of the 24 years, but the ratio between the two networks is far from stable, and trophic incoherence is higher in the Ownership Network, with a rank correlation of trophic levels that falls from 0.70 in 2000 to 0.55 in 2023.


These results do not imply that a production-based analysis is wrong. They show that the layer chosen changes which countries appear central, and that a map built on the location of production assigns to host economies positions that the ownership map assigns to the countries of the owners. Industrial policy, export controls and supply-chain assessments typically act on one of the two layers, and our evidence suggests that looking at only one of them can leave dependencies hidden. At the same time, differences in topology do not, by themselves, establish differences in effective control or in geopolitical vulnerability, since we observe who owns the production but not how control is exercised. Nor can we say why some countries gain centrality when flows are attributed to owners. The Netherlands, Switzerland, Canada and the United Kingdom are among them, but our data do not allow us to tell whether this reflects the location of corporate headquarters, holding structures, or other features of multinational groups.

Our results must be read in light of several limitations. Ownership is attributed according to majority control by the ultimate owner, which disregards minority stakes and shared control. It is also modelled at the level of country and industry, under the assumption that the transactions of a foreign-owned node are distributed across owner countries in proportion to gross output, and not observed transaction by transaction. The quality of the underlying estimates is heterogeneous across countries, so the results for small and non-OECD economies should be treated with caution. The Rest of the World is a single node that aggregates economies we cannot distinguish, so its position does not describe any individual country, and for this reason we compute betweenness without it. The community partitions depend on the algorithm and on the choices made to apply it, and our network weights are intermediate input flows weighted by the value-added coefficient of the supplying node. Finally, the analysis considers a single final-demand target, electronics, and sums the contributions of all supplying and using industries by country, so that it cannot tell which industries account for each link.

Several extensions follow naturally. The first is to ask whether the gap between production and ownership is specific to electronics or a more general feature of global value chains. Sectors such as automotive, pharmaceuticals and chemicals differ in technological complexity, concentration and multinational ownership structures, and a comparison across sectors would show whether ownership systematically amplifies concentration and reshapes communities. The second is to explain the cross-country variation in the gap, relating the change in position between the two networks to country characteristics such as the tax regime, institutional quality or bilateral treaties. The third, following \citet{acemoglu2012}, is to ask whether a shock to a given node propagates differently through the two networks. The comparison between production and ownership offers, more broadly, a way to study the relationship between network topology and the geography of economic command. 

\pagebreak
\bibliography{OwnershipNet_references.bib}
\pagebreak

\appendix
\section{Methodological details}
\label{app:method}

\paragraph{Path length.}
Both networks are essentially complete: in every year, more than 99.4\% of the $81\times 80$ ordered pairs of economies carry a strictly positive flow. Unweighted path measures (average path length, diameter, coverage) are therefore uninformative, since almost every shortest path has length one, and all structural information resides in the weights. We define the distance along the arc $i\to j$ as
\begin{equation}
	d_{ij,t} \;=\; \frac{T_t}{W_{t,ij}}, \qquad T_t=\mathbf{1}^{\top}W_t\mathbf{1},
	\label{eq:dist}
\end{equation}
that is, the inverse of the share of arc $i\to j$ in the total flow: the stronger the link, the shorter the distance. The normalization by $T_t$ is needed because total weight grows over time (from 681 billion to 1.23 trillion USD between 2000 and 2023, a factor of 1.8), so that raw inverse weights would mix changes in structure with changes in the nominal size of the system. $T_t$ is the same in the two networks (Section~\ref{sec:construction}), hence the normalization does not affect the ratio between the path lengths of $G^{own}$ and $G^{loc}$. Shortest paths are computed with Dijkstra's algorithm on the off-diagonal arcs of all 81 nodes. We report the average over ordered pairs of distinct nodes, $L_t$, and the weighted diameter, i.e.\ the maximum shortest-path distance. The diameter is determined by a single pair of economies and is accordingly more volatile than the average. 

\paragraph{Betweenness.}
To identify which economies act as intermediaries on the strongest connections, we compute directed betweenness centrality on the distances $1/W_{ij}$ (the measure is invariant to the scale of the distances, so the normalization in Eq.~\eqref{eq:dist} is immaterial here):
\begin{equation}
	b_k \;=\; \frac{1}{(n-1)(n-2)}\sum_{i\neq k\neq j}\frac{\sigma_{ij}(k)}{\sigma_{ij}},
	\label{eq:betw}
\end{equation}
where $\sigma_{ij}$ is the number of shortest paths from $i$ to $j$ and $\sigma_{ij}(k)$ is the number of those passing through $k$. Intuitively, a country has high betweenness when many of the strongest supply routes between other countries pass through it instead of going directly from origin to destination. We exclude the diagonal and, in this exercise, the rest-of-the-world aggregate ($n=80$): ROW is a composite of many economies and an intermediary role attributed to it has no economic interpretation. Although the graph is essentially complete, flows are highly uneven, and the shortest path between many pairs runs through a few large hubs rather than along the direct arc.
The set of arcs lying on at least one shortest path, which we call the \emph{metric backbone}, is a very small subset of the arcs (Section~\ref{sec:res}), and betweenness is different from zero for few nodes only. For this reason we report values rather than ranks, since ranks among nodes with zero betweenness are ties, and we do not interpret values below about 0.05. 

\paragraph{Trophic levels.}
To order countries along the supply chain we use trophic levels and trophic incoherence \citep{johnson2014trophic,mackay2020directed}, in the generalized version defined for networks with cycles. We read the arc $i\to j$ as the flow supplied by country $i$ to country $j$, so that a country that mainly supplies others has a low level and is upstream, while a country that mainly uses the inputs of others has a high level and is downstream. Let $w^{in}_i=\sum_j W_{ji}$ and $w^{out}_i=\sum_j W_{ij}$ be the total flow received and supplied by country $i$. The vector of levels $h$ solves
\begin{equation}
	\Lambda h \;=\; w^{in}-w^{out}, \qquad \Lambda=\mathrm{diag}\!\left(w^{in}+w^{out}\right)-W-W^{\top}.
	\label{eq:troph}
\end{equation}
These are the levels that minimize the trophic incoherence
\begin{equation}
	F_0 \;=\; \frac{\sum_{i,j} W_{ij}\,\left(h_j-h_i-1\right)^2}{\sum_{i,j} W_{ij}},
	\label{eq:f0}
\end{equation}
where $h_j-h_i$ is the difference in level along the arc $i\to j$. The index $F_0$ is zero in a perfectly coherent network, in which every arc climbs exactly one level, and it increases as the flows depart from this hierarchy. Since $\Lambda$ is singular, the levels are defined up to an additive constant: we solve Eq.~\eqref{eq:troph} by least squares and shift the levels so that the lowest is equal to one. As for betweenness, we exclude the diagonal and the rest-of-the-world aggregate ($n=80$), since a level attributed to a composite of many economies has no economic interpretation. We report $F_0$, the standard deviation of the levels and, for each country, the difference between its level in the Ownership and in the Production Network. 


\end{document}